\documentclass[epj,nopacs]{svjour}

\usepackage{graphicx}
\usepackage{amsmath,amssymb}
\usepackage{booktabs}
\usepackage{array}
\usepackage[colorlinks,citecolor=blue,urlcolor=blue,linkcolor=blue]{hyperref}
\usepackage{orcidlink}

\newcolumntype{L}[1]{>{\raggedright\arraybackslash}p{#1}}
\journalname{Noname}
\def\ackname{Acknowledgements\runinend}
\makeatletter
\let\if@runhead\iffalse
\let\svjabstractname\abstractname
\renewcommand{\abstractname}{}
\newenvironment{columnabstract}{\par\noindent{\sffamily\bfseries\svjabstractname}\enspace\ignorespaces}{\par\addvspace{5mm}}
\makeatother

\makeatletter
\@ifundefined{inst}{}{}
\@ifundefined{email}{\newcommand{\email}[1]{\texttt{#1}}}{}
\makeatother

\begin{document}

\title{Probing semi-visible jets at the FCC-hh with interpretable machine learning}

\author{Yal\c{c}{\i}n G\"uler\,\orcidlink{0000-0001-7598-5252}$^{\ast}$}
\authorrunning{Yal\c{c}{\i}n G\"uler}

\institute{Department of Engineering Basic Sciences, Faculty of
Engineering and Natural Sciences, Konya Technical University, Konya,
42250, T\"urkiye}

\date{Received: date / Accepted: date}

\abstract{}

\maketitle
{\renewcommand{\thefootnote}{\ensuremath{\ast}}\footnotetext[1]{\email{yguler@ktun.edu.tr}}}

\begin{columnabstract}
Strongly coupled dark sectors with a
leptophobic $Z'$ portal predict semi-visible jets, jets with
an invisible component. We
present, to our knowledge, the first detector-simulated sensitivity
projection for $s$-channel semi-visible jets at the FCC-hh
(100~TeV, 30~ab$^{-1}$), using Pythia~8 Hidden Valley
showers and the Delphes FCC-hh card,
without pileup. A window analysis, checked against the CMS cut flow
at 13~TeV, gives expected significances and 95\% CL limits
in the $(m_{Z'}, r_{\mathrm{inv}})$ plane,
recast into the $(m_{Z'}, g_q)$ plane; the background includes
$W/Z$ emission inside QCD dijet events, 26--27\%
of the total above 10~TeV. A sideband fit with a profiled
background function reaches a local $5\sigma$ significance at 19 of 30 grid points,
up to 20~TeV for $r_{\mathrm{inv}}\leq0.3$, and excludes 22 (none at 30~TeV),
provided the functional family describes the true background, which the simulation cannot
establish at the required precision; with the degree chosen on the data and the
quantified corrections applied, 17--19 remain. Counting with a known background gives
22 and 24; with an unconstrained 3\%
normalization uncertainty every mass is
systematics-limited. A mass-windowed substructure
classifier at 70\% signal efficiency reduces the background
by factors of 22--365 at three reference points and restores
$Z>5$ at 21 points, but relies on $p_TD$ and constituent
multiplicity, is sensitive to soft-constituent modelling and not demonstrated under pileup. SHAP attributions of the thirty
classifiers map how discriminating
information migrates between substructure and kinematic observables.
\end{columnabstract}

\section{Introduction}
\label{sec:intro}

The existence of dark matter is established by extensive astrophysical
and cosmological evidence~\cite{Persic:1995ru,Clowe:2006eq,Planck:2018vyg}, while its
particle nature remains
unknown~\cite{Jungman:1995df,Cirelli:2024ovf}. Confining dark
sectors, in which a new non-Abelian gauge group binds dark quarks into
dark hadrons~\cite{Bai:2013xga,Beauchesne:2018myj,Asadi:2026mip}, provide a
theoretically motivated framework for composite dark matter, realized
in the Hidden Valley
scenario~\cite{Strassler:2006im,Strassler:2006ri,Han:2007ae} and
developed into the semi-visible jet signature in
Refs.~\cite{Cohen:2015toa,Cohen:2017pzm,Albouy:2022cin}.
When the dark sector couples to the Standard Model (SM) through a
TeV-scale leptophobic $Z'$ mediator~\cite{Langacker:2008yv}, dark
quark pair production
initiates a dark parton shower whose hadronization yields a mixture of
stable (invisible) and unstable (visibly decaying) dark
mesons~\cite{Beauchesne:2018myj,Bernreuther:2019pbl}. The
resulting collider signature -- closely related to other dark-shower
signatures such as emerging jets~\cite{Schwaller:2015zet} -- is a pair
of \emph{semi-visible jets}
(SVJs): wide hadronic jets interleaved with missing transverse momentum
($p_T^{\mathrm{miss}}$) aligned with the jet axis, parameterized by the
invisible fraction $r_{\mathrm{inv}}$.

Dedicated searches at the LHC have established the experimental
maturity of this signature. The CMS Collaboration performed the first
search for resonant SVJ production~\cite{CMS:2021dzg}, and ATLAS has
searched for resonant SVJ production, excluding
$Z'$ masses between 2.0 and 3.2~TeV at 95\% CL for an invisible
fraction (there denoted $R_{\mathrm{inv}}$)
between 0.2 and 0.37 with 140~fb$^{-1}$ of Run-2
data~\cite{ATLAS:2025svj}, with numerical results available on
HEPData~\cite{ATLAS:2025svjHEPData}; CMS has recently extended the
programme to lepton-enriched semi-visible jets with a dual
machine-learning strategy~\cite{CMS:2026svjlep} including $\tau$-enriched final states, first shown as a preliminary
result~\cite{CMS:2026svjtau}. Since
the ATLAS benchmark differs
from the CMS-lineage one adopted here in couplings and jet definition
($g_q=1$, $N_c=3$, $R=0.4$), comparisons to it in this work are made
with this convention difference noted.
These dedicated searches sit within a broader ATLAS and CMS programme
on strongly coupled dark sectors~\cite{CMS:2024zqs}, including searches for fully visible
dijet resonances of dark quarks~\cite{ATLAS:2023swj}, for
non-resonant ($t$-channel) semi-visible jet
production~\cite{ATLAS:2023nrsvj,CMS:2026tchan}, for
dark mesons decaying to top and bottom
quarks~\cite{ATLAS:2024dmtb}, and for emerging jets with displaced
dark-hadron decays~\cite{CMS:2018bvr,CMS:2024gfx,ATLAS:2025ej}.
Machine-learning techniques play an increasing role in these analyses
and in phenomenological studies, including graph
networks~\cite{Bernreuther:2020vhm}, transformer-based emerging-jet
taggers~\cite{ATLAS:2025ej}, autoencoder-based anomaly
detection~\cite{Canelli:2021aps,CMS:2025wnae},
self-supervised representations~\cite{Favaro:2025pgz}, combinations
of event-level kinematics with substructure networks for $s$-channel
semi-visible jets~\cite{Avendano-Bernal:2026gax}, the regression of the
invisible fraction itself~\cite{Li:2026rfq},
and mappings of network information onto interpretable substructure
bases~\cite{Faucett:2022zie,Agarwal:2020fpt}. The signature space itself continues to
broaden: photon-enriched semi-visible jets, in which an auxiliary
axion-like-particle portal adds collimated photons to the dark shower,
have recently been proposed and probed with a deep-learning
substructure tagger at the LHC, with projected sensitivity to mediator
masses of about 5~TeV~\cite{Cazzaniga:2024pej}.

The prospects of future colliders, by contrast, remain largely
unexplored. A recent study quantified the reach of the
FCC-ee~\cite{FCC:2019eecdr} for Higgs-portal production of a strongly
interacting dark sector~\cite{Cazzaniga:2026fcc}, exploiting the clean $e^+e^-$
environment and a graph-network tagger at low $r_{\mathrm{inv}}$, and
the Snowmass study of jets at future colliders discussed semi-visible jets
among the uncovered scenarios in 2022~\cite{Bonilla:2022wzp}. To our knowledge, as of November 2026, no
corresponding assessment of semi-visible jets exists for the FCC-hh:
the earlier 100~TeV study of dark-sector mediators uses simplified
mono-jet and multijet$+p_T^{\mathrm{miss}}$ models without a dark
shower~\cite{Harris:2015kda}, the 100~TeV physics report discusses
dark-QCD signatures and, for the $Z'$ semi-visible-jet signature,
quotes only that the projected LHC reach of 3.5~TeV should scale up to
20~TeV, without a dedicated
analysis~\cite{Golling:2016gvc}, and the one study that
employs Hidden Valley showers at a 100~TeV collider addresses fully
visible multi-boson final states from electroweak compositeness,
without an invisible component or a detector
simulation~\cite{Cacciapaglia:2025mbs}. At the FCC-hh the 100~TeV
center-of-mass energy opens direct $s$-channel production of $Z'$
mediators with masses of $\mathcal{O}(10\text{--}30)$~TeV -- a regime
kinematically inaccessible at the LHC and qualitatively distinct in
jet topology: SVJs from such heavy resonances are strongly boosted,
compressing their substructure and modifying the balance between
event-level kinematics and jet-shape information. Quantifying the
FCC-hh reach, and understanding \emph{which} observables carry the
discriminating information across this extended parameter space, is
the goal of this work. The 100~TeV energy is the benchmark of the
conceptual design report~\cite{FCC:2019cdr}; the 2025 feasibility-study
baseline foresees a center-of-mass energy of about
85~TeV~\cite{FCC:2025manifesto,ESPP:2025bb,Mastrapasqua:2026pos,FCC:2025fsr2}.
The accelerator goal is about 20~ab$^{-1}$ in each of the two
general-purpose experiments over 25 years of
operation~\cite{FCC:2019cdr,FCC:2025fsr2}. The 30~ab$^{-1}$ used here
is the benchmark of the FCC-hh physics studies, which assumes that the
results of the two experiments are at least partly
combined~\cite{FCC:2019cdr,ESPP:2025bb,Mastrapasqua:2026pos}. The reach quoted at the highest mediator masses, where
the parton luminosities fall fastest with the mass, is to be read with
the energy difference in mind.

The contributions of this paper are threefold. First, we provide
what is, to our knowledge, the first detector-simulated
sensitivity projection for $s$-channel
$Z'$-portal SVJs at the FCC-hh with 30~ab$^{-1}$: a cut-based window
analysis presented as significance maps and $\sigma\times\mathcal{B}$
limits in the $(m_{Z'}, r_{\mathrm{inv}})$ plane and recast into the
$(m_{Z'}, g_q)$ coupling plane, with a background model that includes
the electroweak-boson radiation inside QCD dijet events; a windowed
classifier is then deployed as an additional selection and for
interpretation. Second, we check the generation and
selection chain at 13~TeV against the published CMS cut flow and QCD
$R_T$ tail before moving to 100~TeV; this check does not cover the
substructure observables, the classifier or the detector response at
100~TeV. Third, using SHAP-based model interpretation we characterize
the evolution of observable importance as a function of
$r_{\mathrm{inv}}$ and the mediator mass -- to our knowledge the first
SHAP-based map of the discriminating observables across the $(m_{Z'},
r_{\mathrm{inv}})$ plane for a semi-visible-jet classifier -- extending
observable-level studies of the parameter dependence of SVJ
substructure~\cite{Kar:2020bws,Cohen:2020afv,Faucett:2022zie} and the
SHAP ranking, at a single benchmark point, of a photon-enriched
tagger~\cite{Cazzaniga:2024pej} to a map across the model parameter
space, and connecting the low-$r_{\mathrm{inv}}$ strategy transition
observed at the FCC-ee~\cite{Cazzaniga:2026fcc} to the hadron-collider
environment. Machine-learning jet tagging at FCC-hh kinematics has
itself been studied for ultra-boosted SM jets~\cite{Bhattacharyya:2025fcc},
and Shapley-value interpretation of collider classifiers is
established~\cite{Grojean:2020ech,Khot:2022aky,Bhattacherjee:2022gjq,Vent:2025ufb};
the novelty claimed here is the semi-visible-jet map, not the method.

\section{Signal model and benchmarks}
\label{sec:model}

\begin{figure}
\centering
\includegraphics[width=0.9\columnwidth]{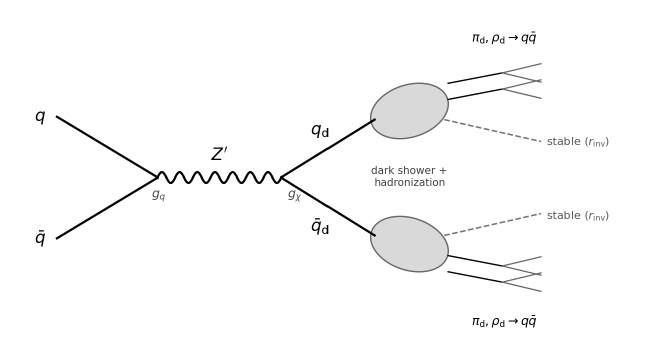}
\caption{The simulated process, matching the analysis chain. Left:
the leading-order hard process $q\bar q\to Z'\to
q_{\mathrm{d}}\bar q_{\mathrm{d}}$ with couplings $g_q$ and
$g_{\chi}$ -- the single diagram generated at this order in the
\textsc{DMsimp} $s$-channel model. Right: the \textsc{Pythia}~8
Hidden Valley stage applied to each dark quark: dark parton shower and
dark hadronization (shaded), after which the flavour-diagonal dark
mesons $\pi_{\mathrm{d}},\rho_{\mathrm{d}}$ decay promptly to SM quark
pairs (solid, forked lines; a phenomenological decay prescription, see text) while the stable
fraction $r_{\mathrm{inv}}$ escapes detection (dashed), producing the
semi-visible jet topology.}
\label{fig:feyn}
\end{figure}

We consider the $s$-channel simplified model of the Snowmass dark
shower report~\cite{Albouy:2022cin}: a leptophobic $Z'$ coupling to SM
quarks with strength $g_q$ and to dark quarks with strength $g_{\chi}$,
with a dark sector gauge group $SU(N_{c}^{\mathrm{dark}})$ and
$n_f^{\mathrm{dark}}$ flavours; the simulated process is sketched in
Fig.~\ref{fig:feyn}.
The benchmark follows the CMS search configuration through the public
\texttt{svjHelper} lineage, the configuration also used in the recent
regression study of the invisible fraction at the
LHC~\cite{Li:2026rfq}; its parameters and the signal grid are listed in
Table~\ref{tab:benchmark}, the confinement scale following the empirical
$\Lambda_{\mathrm{d}}^{\mathrm{peak}}$ prescription~\cite{CMS:2021dzg,Albouy:2022cin}. The vector-meson fraction is the fraction of vector
mesons among the produced dark mesons, $V/(V+PS)$; its value is the
spin-counting expectation for the degenerate
$\pi_{\mathrm{d}},\rho_{\mathrm{d}}$ spectrum of the
benchmark~\cite{Pythia:HVmanual}, and the mass-dependent prescription
of Ref.~\cite{Liu:2025bbc} reduces to it in the same limit. The stable
dark-matter states into which the dark mesons decay invisibly are
massless in the generator and are distinct from the fermion $\chi$ of
the \textsc{DMsimp} model used below for the cross-section
calculation. With the $N_c^{\mathrm{dark}}n_f^{\mathrm{dark}}=4$
dark-quark states of the benchmark the $Z'$ is narrow: in the
massless-fermion approximation
$\Gamma/m \simeq (3\sum_q g_q^2 + N_c^{\mathrm{dark}}n_f^{\mathrm{dark}}\,g_{\chi}^2)/(12\pi)
= (1.125+1)/(12\pi)\simeq5.6\%$,
with the sum running over the six SM quark flavours, and the dark
branching fraction is
$\mathcal{B}_{\mathrm{dark}}=N_c^{\mathrm{dark}}n_f^{\mathrm{dark}}g_{\chi}^2/
(3\sum_q g_q^2+N_c^{\mathrm{dark}}n_f^{\mathrm{dark}}g_{\chi}^2)=47\%$,
the value of the LHC Dark Matter Working Group
convention~\cite{Abercrombie:2015wmb}. The \textsc{DMsimp}
implementation used for the cross-section calculation distributes the
invisible width over a single dark flavour, $\mathcal{B}(\chi)=18.18\%$,
so production cross sections are converted between the two conventions as
$\sigma_{\mathcal{B}_{\mathrm{dark}}} = \sigma_{\textsc{DMsimp}}\times
\mathcal{B}_{\mathrm{dark}}/\mathcal{B}(\chi) =
\sigma_{\textsc{DMsimp}}\times 0.47/0.1818$,
verified directly against the generator banner; the same
four-flavour width is used consistently in the coupling recast of
Sec.~\ref{sec:results}. Throughout, $\sigma\times\mathcal{B}$ denotes
the on-shell (narrow-width) cross section of the resonance, defined in
Sec.~\ref{sec:simulation}.
The invisible fraction $r_{\mathrm{inv}}$ is defined as the average
fraction of stable dark hadrons in the shower and is implemented,
following the \texttt{svjHelper} lineage, at the level of the
dark-hadron decay tables: each dark pion and dark vector meson decays
to a stable dark-matter pair with probability $r_{\mathrm{inv}}$ and
to a Standard-Model quark pair otherwise (mass-weighted for the
pseudoscalar, flavour-democratic for the vector meson), so that the
expected invisible momentum fraction of the shower equals
$r_{\mathrm{inv}}$. These prompt decays are a phenomenological prescription of the CMS
lineage and not a consequence of the production portal: a purely vector $Z'$
coupling does not mediate the decay of the pseudoscalar dark pions to SM
quarks~\cite{Cazzaniga:2024pej}, so that an additional decay operator is implied
and is not specified here. This is the input definition of the CMS lineage;
the invisible energy fraction realised in a given jet fluctuates
around it, and the relation between the input and the realised fraction
depends on the flavour structure of the dark
sector~\cite{Buckley:2025hty,Li:2026rfq}. In the generator the $Z'$ is realized as the
Hidden Valley resonance with a forced narrow width
($\Gamma_{\rm gen}=0.01$~GeV), decaying to dark
quarks with a 98.2\% branching fraction and democratically to the six
SM quark flavours otherwise; the events with an SM decay are kept in
the samples and in the acceptance denominators. The acceptances quoted below are
therefore $0.982\,A_{\rm dark}+0.018\,A_{\rm SM}$, whereas the normalization
$\sigma\mathcal{B}$ already contains $\mathcal{B}_{\mathrm{dark}}$: the yield used here is therefore
$0.982+0.018\,A_{\rm SM}/A_{\rm dark}$ times that of the dark decays alone, i.e. lower by at most
1.8\% for $A_{\rm SM}\leq A_{\rm dark}$ (the limit $A_{\rm SM}=0$; SM dijet decays carry no genuine
missing momentum apart from semileptonic heavy-flavour decays). $A_{\rm SM}$ was not determined
separately and no correction is applied. The dark confinement
scale is set explicitly to the value above (\texttt{HiddenValley:setLambda}).
The signal grid of Table~\ref{tab:benchmark} spans six mediator masses and five invisible fractions.

\begin{table}
\caption{Benchmark parameters of the signal model (CMS-lineage configuration, see text) and the signal grid.}
\label{tab:benchmark}
\centering
\small
\setlength{\tabcolsep}{4pt}
\begin{tabular}{ll}
\hline\noalign{\smallskip}
Parameter & Value \\
\noalign{\smallskip}\hline\noalign{\smallskip}
Dark colours and flavours & $N_c^{\mathrm{dark}}=n_f^{\mathrm{dark}}=2$ \\
Dark-hadron mass scale $m_{\mathrm{dark}}$ & 20~GeV \\
Confinement scale $\Lambda_{\mathrm{d}}$ & 35.15~GeV$^{a}$ \\
Dark-quark mass $m_{q_{\mathrm{d}}}$ & 10~GeV \\
Vector-meson fraction $\mathrm{probVector}$ & 0.75 \\
Couplings $g_q$, $g_{\chi}$ & 0.25, 0.5 \\
\noalign{\smallskip}\hline\noalign{\smallskip}
Mediator mass $m_{Z'}$ [TeV] & 2, 5, 10, 15, 20, 30 \\
Invisible fraction $r_{\mathrm{inv}}$ & 0.1, 0.3, 0.5, 0.7, 0.9 \\
\noalign{\smallskip}\hline\noalign{\smallskip}
\multicolumn{2}{l}{$^{a}$ $\Lambda_{\mathrm{d}}=3.2\,(m_{\mathrm{dark}}/\mathrm{GeV})^{0.8}~\mathrm{GeV}$}
\end{tabular}
\end{table}

\section{Simulation setup and validation at 13 TeV}
\label{sec:simulation}

\subsection{Event generation}
\begin{figure}
\centering
\includegraphics[width=\columnwidth]{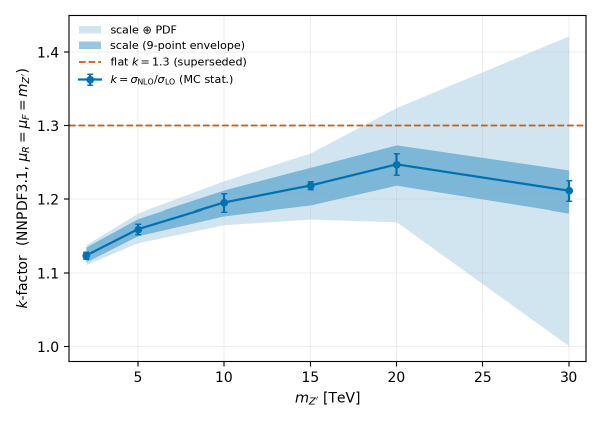}
\caption{NLO $k$-factor for $pp\to Z'\to\chi\bar\chi$ at
$\sqrt{s}=100$~TeV as a function of the mediator mass, with
Monte-Carlo-statistical error bars, the nine-point scale envelope
(inner band) and the scale~$\oplus$~PDF uncertainty (outer band). The
dashed line marks the flat $k=1.3$ reference, which approximates the
effective factor on the CMS-lineage LO baseline (see text); the
common-baseline $k$ shown here stays below it at all masses and
outside its uncertainty band below 20~TeV, motivating the dedicated
per-mass calculation.}
\label{fig:kfactor}
\end{figure}

Signal events are generated with \textsc{Pythia}~8.312~\cite{Bierlich:2022pyt} Hidden Valley
showers~\cite{Carloni:2010hv,Carloni:2011hv} using the CP2 tune~\cite{CMS:2019tunes} with the NNPDF3.1 LO PDF set~\cite{NNPDF:2017pdf}.
The Hidden Valley fragmentation parameters are the defaults of version
8.312; later versions renamed and retuned them~\cite{Pythia:HVmanual}, and the size of the
resulting difference in the substructure observables is not quantified
here. The events are passed
through \textsc{Delphes}~3.5.0~\cite{deFavereau:2013delphes} with the
FCC-hh baseline-detector card distributed with that release~\cite{FCC:2019cdr}. The stable
dark hadrons are declared invisible to the detector simulation, so
that they contribute to $p_T^{\mathrm{miss}}$ and not to the
calorimeter towers; this treatment is verified at generator level at
every grid point. Jets are
clustered with the anti-$k_T$ algorithm~\cite{Cacciari:2008antikt} with $R=0.8$, and $p_T^{\mathrm{miss}}$ is taken from
the \textsc{Delphes} particle-flow reconstruction. Each grid point
comprises $10^5$ events, produced as ten statistically independent
sub-samples. The simulation is
parametric and does not include pileup; at the FCC-hh baseline of up
to $\sim$1000 simultaneous interactions pileup affects the
substructure observables in particular, and the classifier results assume a
mitigation that restores their pileup-free performance, which is not demonstrated here. Signal cross sections
are normalized to a dedicated fixed-order NLO QCD calculation performed
for this work with \textsc{MadGraph5\_aMC@NLO}~\cite{Alwall:2014mg5}
(version 3.5.6, \textsc{DMsimp} $s$-channel spin-1
mediator~\cite{Backovic:2015dmsimp}, NNPDF3.1 NLO parton distributions,
fixed scales $\mu_R=\mu_F=m_{Z'}$) at each of the six mediator masses.
The resulting $k$-factors, $k=\sigma_{\rm NLO}/\sigma_{\rm LO}$
evaluated with a common NLO PDF set, are listed with their uncertainties in
Table~\ref{tab:kfactor} and shown in Fig.~\ref{fig:kfactor}: $k$ rises with the mass up to 20~TeV and is lower at 30~TeV.
The scale uncertainty stays at the level of a few per cent
across the mass range, while the PDF uncertainty grows with the mass and is largest
at 30~TeV, where the cross section probes parton momentum
fractions $x\gtrsim0.3$; the PDF uncertainty dominates the
signal-normalization uncertainty at the high-mass frontier. The
\textsc{Pythia} samples enter the analysis only through the
acceptance. The LO cross sections of the CMS-lineage calculation
(\textsc{MadGraph} LO, NNPDF2.3~LO, dynamical scale), which anchor the
13~TeV validation of Sec.~\ref{sec:validation}, differ from the NLO
values by an effective factor
$k_{\mathrm{eff}}=\sigma_{\rm NLO}/\sigma_{\rm LO}^{\textsc{MG5}}
=1.21$--$1.42$ across the mass range; the flat $k=1.3$ used in that
validation, of the size expected for $s$-channel
simplified models~\cite{Backovic:2015dmsimp}, lies within this range.
The full per-mass normalization is used in every significance and
limit quoted below.

\begin{figure}
\centering
\includegraphics[width=\columnwidth]{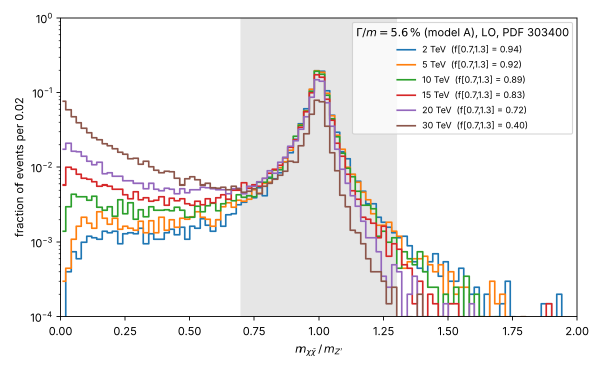}
\caption{Distribution of the invariant mass of the dark-quark pair
relative to the mediator mass in $pp\to\chi\bar\chi$ at LO with the
model-A width ($\Gamma/m=5.6\%$) and the PDF set of the
normalization calculation, for the six mediator masses; the shaded
band is the search window $[0.7,1.3]\,m_{Z'}$, and the legend gives
the fraction of each distribution inside it. The low-mass tail,
enhanced by the parton luminosities, grows with the mediator mass;
the pole-generated signal samples do not contain it, and the signal
normalization is the on-shell cross section (see text).}
\label{fig:lineshape}
\end{figure}

The NLO calculation is performed for $pp\to\chi\bar\chi$ with the
automatic width of the \textsc{DMsimp} model and integrates the full line shape of
the resonance, whereas the signal samples are generated at the pole.
The two differ at high mass: the parton luminosities rise steeply
towards low partonic mass and enhance the off-shell tail of the line
shape below the pole, as shown in Fig.~\ref{fig:lineshape} for the
model-A width of Sec.~\ref{sec:model}. The signal normalization is
therefore the on-shell (narrow-width) cross section,
$\sigma\mathcal{B}k\equiv\sigma(pp\to Z')\,\mathcal{B}_{\mathrm{dark}}\,k$,
obtained by multiplying the converted NLO cross section by
$f_{\rm on}=\sigma(pp\to Z')\,\mathcal{B}(\chi)/\sigma(pp\to\chi\bar\chi)$
evaluated at LO with the same PDF set and width as the normalization
calculation (Table~\ref{tab:kfactor}); $f_{\rm on}$ decreases with the mass, and at 30~TeV
the on-shell cross section is 56.3\% below the full
line-shape cross section. This difference is not included in the signal: the
pole-generated samples do not model it, and for the model-A width it
falls mostly below the search window (Fig.~\ref{fig:lineshape}). The $k$-factor applied is that of the full line shape; the
$k$-factor of the on-shell process $pp\to Z'$, $k_{\rm on}$ in Table~\ref{tab:kfactor},
is close to it up to 20~TeV and larger
at 30~TeV, and is not applied. The PDF
uncertainty of the on-shell cross section, which is the one that applies to
the signal normalization, exceeds that of the full line shape at 20 and 30~TeV,
reaching $\pm37\%$ at 30~TeV (Table~\ref{tab:kfactor}). The on-shell normalization of pole-generated samples also
neglects the effect of the finite width on the window acceptance: folding the line shape of
the model-A width with the window acceptance of the pole samples
gives a ratio of the signal yield used here to the finite-width yield of
0.98--1.085 up to 20~TeV and 0.84--0.90 at 30~TeV.
No correction is applied; by itself the effect changes the
classification of no grid point. The coupling recast of
Sec.~\ref{sec:results} is restricted to the narrow-width regime in
which this normalization applies.

\begin{table*}
\caption{Signal production cross sections for $pp\to Z'\to\chi\bar\chi$
at $\sqrt{s}=100$~TeV (before the dark-hadronization branching
conversion), computed at LO and fixed-order NLO QCD with NNPDF3.1 NLO
PDFs and $\mu_R=\mu_F=m_{Z'}$ over the full line shape. Scale uncertainties are the nine-point
envelope $\mu_{R,F}\to\{0.5,1,2\}\,\mu$; at 2~TeV the
histogram-based envelope centre differs from the fixed-scale result by
4\%, so the scale uncertainty there should be read as $\lesssim5\%$.
PDF uncertainties are those of the 100-replica NNPDF3.1 ensemble. The quoted $k$ is applied per mass to the signal
normalization, and $f_{\rm on}$ is the on-shell fraction of the
line-shape cross section at LO (see text), by which the signal
normalization is multiplied. The last three columns give the $k$-factor
of the on-shell process $pp\to Z'$, its ratio to $k$ and the PDF uncertainty of the
on-shell process; $k_{\rm on}$ is quoted for comparison
and is not applied.}
\label{tab:kfactor}
\centering
\small
\begin{tabular}{lccccccccc}
\hline\noalign{\smallskip}
$m_{Z'}$ [TeV] & $\sigma_{\rm LO}$ [pb] & $\sigma_{\rm NLO}$ [pb] & $k$ & scale [\%] & PDF [\%] & $f_{\rm on}$ & $k_{\rm on}$ & $k_{\rm on}/k$ & PDF$_{\rm on}$ [\%] \\
\noalign{\smallskip}\hline\noalign{\smallskip}
2 & 8.96 & $10.07\pm0.05$ & 1.12 & $+1.0/-0.8$ & $\pm0.8$ & 0.993 & $1.12$ & 1.00 & $\pm0.8$ \\
5 & 0.325 & $0.377\pm0.002$ & 1.16 & $+1.2/-0.8$ & $\pm1.4$ & 0.980 & $1.15$ & 0.99 & $\pm1.4$ \\
10 & 0.0180 & $0.0215\pm0.0002$ & 1.20 & $+1.4/-1.5$ & $\pm2.0$ & 0.953 & $1.17$ & 0.98 & $\pm2.1$ \\
15 & $2.43\times10^{-3}$ & $(2.96\pm0.01)\times10^{-3}$ & 1.22 & $+2.0/-2.2$ & $\pm3.0$ & 0.898 & $1.20$ & 0.99 & $\pm3.4$ \\
20 & $4.73\times10^{-4}$ & $(5.89\pm0.07)\times10^{-4}$ & 1.25 & $+2.1/-2.3$ & $\pm5.8$ & 0.800 & $1.23$ & 0.99 & $\pm7.3$ \\
30 & $3.54\times10^{-5}$ & $(4.28\pm0.05)\times10^{-5}$ & 1.21 & $+2.3/-2.5$ & $\pm17.2$ & 0.437 & $1.30$ & 1.07 & $\pm37$ \\
\noalign{\smallskip}\hline
\end{tabular}
\end{table*}

QCD multijet background events are generated with the same
\textsc{Pythia}~8.312 build (\texttt{HardQCD:all}) at
$\sqrt{s}=100$~TeV with the same tune and PDF set, as two statistically
independent samples that each cover the full phase space above
$\hat{p}_T^{\min}=200$~GeV, the jet $p_T$ threshold of the selection.
The first employs a biased phase-space sampling
(\texttt{PhaseSpace:bias2Selection}) with compensating
per-event weights propagated through the detector simulation, produced in independent chunks that are each
normalized by their effective luminosity $L_{\mathrm{eff}}=\sum w/\sigma$. The second is an unbiased production
in contiguous $\hat p_T$ slices, each normalized by its generated cross section
(Table~\ref{tab:samples} lists the samples). The
two samples are independent estimates of the same background: in every
search window of Sec.~\ref{sec:results} they agree within $1.8\sigma$
of their combined statistical uncertainties, and they are combined
with weights proportional to their effective statistics
$N_{\rm eff}=(\sum w)^2/\sum w^2$ in the window, so that the background is counted
once with the smallest statistical uncertainty.

\begin{table*}
\caption{Simulated samples at $\sqrt{s}=100$~TeV that enter the signal and background model (see text for the weights and for
the rules by which the samples are combined).}
\label{tab:samples}
\centering
\small
\setlength{\tabcolsep}{4pt}
\begin{tabular}{L{3.5cm}L{4.3cm}L{4.5cm}L{3.6cm}}
\hline\noalign{\smallskip}
Sample & Generation & Phase space in $\hat p_T$ & Events \\
\noalign{\smallskip}\hline\noalign{\smallskip}
Signal, 30 grid points & Hidden Valley shower, generated at the pole & -- & $10^5$ per grid point (ten sub-samples) \\
QCD multijet, weighted & \texttt{HardQCD:all}, biased sampling (\texttt{bias2Selection} with power 4.5) & above 200~GeV & $2\times10^{6}$ weighted events (20 chunks) \\
QCD multijet, sliced & \texttt{HardQCD:all}, unbiased & 14 contiguous slices from 200~GeV to above 26~TeV & $10^5$ per slice (the three slices between 650~GeV and 2~TeV twice) \\
$Z(\to\nu\bar\nu)$+jets, $W(\to\ell\nu)$+jets & \texttt{WeakBosonAndParton}; 200--1000~GeV slice: biased sampling (power 5), weighted events & inclusive above 200~GeV; slices 1--2.5, 2.5--6 and $>6$~TeV; slice 200--1000~GeV & $10^5$ per sample; 50\,000 ($Z$) and 50\,000 ($W$) in the 200--1000~GeV slices \\
$t\bar t$ & \texttt{Top}; 200--1000~GeV slice: biased sampling (power 5), weighted events & inclusive above 200~GeV; slices 1--2.5 and $>2.5$~TeV; slice 200--1000~GeV & $10^5$ per sample; 300\,000 in the 200--1000~GeV slice \\
$W/Z$ radiation in QCD dijet events & electroweak shower with its veto, shower bosons forced into the neutrino channels & eight slices from 400~GeV & 1\,500\,000 in total: $10^5$ per slice above 700~GeV, except 500\,000 (1--1.5~TeV) and 300\,000 (1.5--2.5~TeV); 200\,000 (400--700~GeV) \\
\noalign{\smallskip}\hline
\end{tabular}
\end{table*}

Electroweak backgrounds -- $Z(\to\nu\bar\nu)$+jets,
$W(\to\ell\nu)$+jets ($\ell=e,\mu,\tau$) and $t\bar t$ -- are generated with the same
\textsc{Pythia} build (\texttt{WeakBosonAndParton} and \texttt{Top}
hard processes), each as an inclusive sample with
$\hat p_T>200$~GeV, as $\hat p_T$ slices above 1~TeV, and as 200--1000~GeV slices
that complete the partition of the phase space above 200~GeV
(Table~\ref{tab:samples}). Since the inclusive samples contain the sliced phase
space, the two are never added: the 2~TeV window uses the inclusive
samples, and the windows from 5~TeV upwards use the slices. In the binned spectrum and in the inclusive training
the inclusive samples are used for $m_T<3.5$~TeV and the slices above. The
partition is checked against the inclusive samples in the windows
where the latter have statistics: at 2~TeV the inclusive samples and
the sum of the slices agree within $1\sigma$ for all three processes, and the only deviation beyond $2\sigma$ in the 2 and 5~TeV
windows, for $W(\ell\nu)$+jets at 5~TeV, is attributed to a fluctuation of the
11 events that the inclusive sample holds in that window. The
200--1000~GeV slices contribute to the electroweak window background at 5, 10
and 15~TeV and have no event at 20 and 30~TeV;
the low-$\hat p_T$ electroweak contribution at these two masses is not
resolved by the present samples and is not included. An extrapolation of the $m_T$ tails of
the samples without an event in a window stays at the per-cent level
of the window background up to 15~TeV and reaches 20.5\% at 30~TeV,
with the $t\bar t$ slice as its largest part. The $t\bar t$ samples start at $\hat p_T=200$~GeV, although
most of the $t\bar t$ cross section lies below: a generator-level production of that region
shows that $t\bar t$ pairs recoiling against hard initial-state radiation reach the windows,
with yields of a few per cent of the window background where they are
measured. This component is not part of the background model.

A background that the usual $V$+jets samples do not contain is the emission of
a $W$ or $Z$ boson inside a QCD dijet event: when the boson decays to
neutrinos (or to a charged lepton that is lost inside the jet), the
missing momentum is aligned with a jet exactly as in the signal, and
the event passes the alignment-based selection with its full QCD
cross section. In the $V$+jets samples above the boson recoils
against the jets; the collinear emission is a separate, shower-level
process. It is simulated by switching on the electroweak shower of
\textsc{Pythia} in QCD dijet events
(\texttt{TimeShower:weakShower}, \texttt{SpaceShower:weakShower},
with the \texttt{WeakShower:vetoWeakJets} veto against double counting
with the $V$+jets matrix elements) in unbiased $\hat p_T$ slices
from 400~GeV upwards; the shower bosons are forced into their
neutrino channels and every event is weighted by the corresponding
branching fraction (the mean for events with several
bosons, and zero for generated events without a shower
boson, which are already represented by the QCD samples). Events
with several bosons carry a minor part of the window yield
of this component; with the upper or the lower limit of their weight
no grid point moves across the $5\sigma$ or the exclusion threshold of
Sec.~\ref{sec:sensitivity}. The complementarity of the veto with the
$2\to2$ $V$+parton samples used here was examined at generator level
by classifying the selected events with the measure of the veto, the $k_T$ distance
evaluated on the hardest boson and the two leading jets. The part of
the vetoed shower sample that this classification still
places in the $V$+jet-like region corresponds to
2.1--6.7\% of the total window background; it is an upper bound on a double counting and
not a measurement of one, because the veto acts on the partons at the
emission and the classification on the final jets. No correction
is applied. The range of $\hat p_T$ below 400~GeV is not part of the background model: a generator-level production of
the 200--400~GeV slice gives $1.33 \pm 0.56$\% of the 2~TeV window background and no event in
the other windows. This component supplies 7\% of
the total window background at 2~TeV, 17\% at 5~TeV and
26--27\% from 10 to 30~TeV (Sec.~\ref{sec:sensitivity}).

\subsection{Validation against LHC results}
\label{sec:validation}
The generation and selection chain is checked at 13~TeV against the published CMS
search~\cite{CMS:2021dzg} using its HEPData record; the comparison covers the
selection cut flow and the QCD $R_T$ tail and does not test the substructure
observables, the classifier or the detector response at 100~TeV. At 13~TeV the events are passed through the ATLAS card
distributed with \textsc{Delphes}~3.5.0, with the jet radius set to 0.8 and the same treatment of the stable dark hadrons;
the FCC-hh card is not used in this check. For the reference
point $(m_{Z'},r_{\mathrm{inv}})=(2.5~\mathrm{TeV},0.3)$ the predicted cross section
$\sigma_{\mathrm{LO}}\times\mathcal{B}_{\mathrm{dark}}$-converted
$\times\,k$, with the flat factor $k=1.3$ defined on the
CMS-lineage LO baseline as above, reproduces the CMS theory curve
to within 1.4\%; the CMS observed limit at this point lies below the theory curve and below our prediction alike. The stage-by-stage
relative efficiencies are compared with the published CMS cutflows in
Table~\ref{tab:cutflow}, applying the CMS preselection in the CMS
order at the two CMS mass points bracketing the reference point. The
five stages agree with CMS within 2 points at both
mass points; the products of the five preselection stages
and their ratios to the CMS products are given in the last rows of Table~\ref{tab:cutflow}.
Since the efficiency of a requirement depends on the stage at which it is
applied, Table~\ref{tab:cutflow} compares each stage at the same position. The parametric
$p_T^{\mathrm{miss}}$ modelling is probed on the background side with
a dedicated 13~TeV QCD multijet sample ($4\times10^{5}$ weighted
events produced through the same 13~TeV chain), compared with the
$N{-}1$ $R_T$ distribution published for the CMS QCD simulation~\cite{CMS:2021dzg}, in which every other
preselection requirement is applied and the $R_T$ requirement is omitted. The
ratio of the QCD fractions passing $R_T>0.15$ in our simulation and in the CMS full simulation is
$0.91\pm0.11$, compatible with unity.

\begin{table}
\caption{Relative efficiency (in \%) of each stage of the CMS
preselection at 13~TeV, applied in the CMS order to our simulation at
the two CMS mass points ($r_{\mathrm{inv}}=0.3$), compared with the
published CMS cutflows (HEPData record of Ref.~\cite{CMS:2021dzg}).
Each entry is the efficiency of that stage relative to the previous
one; the last rows give the product of the five stages (``All five stages'') and its ratio to the CMS product.}
\label{tab:cutflow}
\centering
\small
\setlength{\tabcolsep}{3.5pt}
\begin{tabular}{lcccc}
\hline\noalign{\smallskip}
 & \multicolumn{2}{c}{$m_{Z'}=2.1$~TeV} & \multicolumn{2}{c}{$m_{Z'}=3.1$~TeV} \\
Selection stage & CMS & this work & CMS & this work \\
\noalign{\smallskip}\hline\noalign{\smallskip}
Two jets ($p_T$, $|\eta|$) & 70.4 & 71.9 & 83.5 & 84.7 \\
$R_T>0.15$ & 37.1 & 35.5 & 39.7 & 38.8 \\
$\Delta\eta(J_1,J_2)<1.5$ & 85.0 & 83.5 & 80.0 & 79.2 \\
$m_T>1.5$~TeV & 47.3 & 49.3 & 81.8 & 83.3 \\
$\min\Delta\phi<0.8$ & 90.6 & 92.1 & 87.7 & 87.4 \\
\noalign{\smallskip}\hline\noalign{\smallskip}
All five stages & 9.51 & 9.69 & 19.02 & 18.94 \\
This work / CMS & \multicolumn{2}{c}{1.02} & \multicolumn{2}{c}{1.00} \\
\noalign{\smallskip}\hline
\end{tabular}
\end{table}

\section{Analysis strategy}
\label{sec:analysis}

\subsection{Event selection and observables}
\label{sec:selection}
The two highest-$p_T$ jets of the event, $j_1$ and $j_2$, are required to satisfy
$p_T>200$~GeV and $|\eta|<2.4$; the event is then required to have a
transverse ratio $R_T \equiv p_T^{\mathrm{miss}}/m_T > 0.15$ and
$\min\Delta\phi(j_{1,2},p_T^{\mathrm{miss}})<0.8$, following the CMS
strategy~\cite{CMS:2021dzg}. Here $m_T$ is the transverse mass of the
dijet$+p_T^{\mathrm{miss}}$ system built from the same two jets in the
CMS definition~\cite{CMS:2021dzg},
$m_T^2=m_{jj}^2+2\bigl(E_{T,jj}\,p_T^{\mathrm{miss}}-\vec p_{T,jj}\cdot\vec p_T^{\,\mathrm{miss}}\bigr)$
with $E_{T,jj}=\sqrt{m_{jj}^2+p_{T,jj}^2}$ (alternative mass variables
for semi-visible final states are discussed in
Refs.~\cite{Pedro:2023sdp,Liu:2024svjx}). This single definition is used for every signal
and background sample, for the window counting, the sideband-constrained fit
and the classifier. No lepton veto is applied: the $W(\to\ell\nu)$+jets
and $t\bar t$ components, together 10--30\% of the
total window background across the mass grid
(Sec.~\ref{sec:sensitivity}), are therefore upper estimates, and the
sensitivities are conservative in this respect. The
$\Delta\eta(J_1,J_2)<1.5$ requirement of the CMS preselection is
applied only in the 13~TeV validation (Table~\ref{tab:cutflow}); the
100~TeV analysis uses the minimal common selection above at every
mass, and the dijet rapidity separation is not among the classifier
inputs either. The wide
$R=0.8$ jet radius, inherited from the CMS analysis, is chosen to collect the
fragmentation products of the dark shower, whose angular spread depends on the
dark-shower dynamics (confinement scale, dark-hadron masses) and on the selection, into
single jets whose masses and substructure carry the discriminating
information. Trigger effects are not simulated: the analysis assumes
fully efficient triggering for the selected events, justified by the
multi-TeV $m_T$ scale of every search window, far above any plausible
hadronic-trigger threshold at the FCC-hh.

\begin{figure}
\centering
\includegraphics[width=\columnwidth]{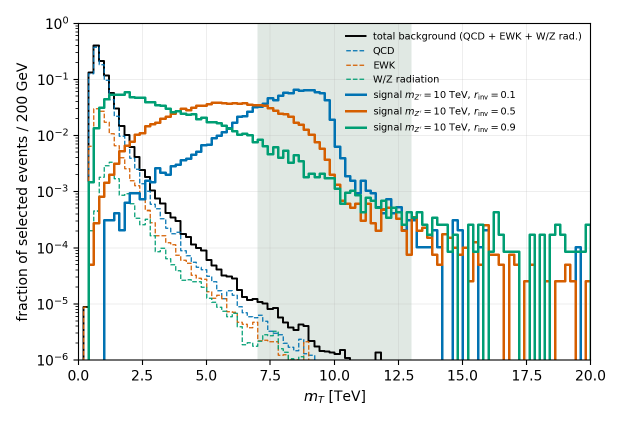}
\caption{Normalized $m_T$ distributions after the analysis selection
for the 10~TeV signal at $r_{\mathrm{inv}}=0.1$, 0.5 and 0.9 (shaded:
the search window) and for the total background model (solid black)
with its components (dashed: QCD from the two combined estimates,
electroweak, $W/Z$ radiation), each normalized to the total. The
signal peak moves below $m_{Z'}$ as the invisible fraction grows
(see text), while the steeply falling background motivates both the
mass-windowed classifier and the functional-form background fit.}
\label{fig:mtshapes}
\end{figure}

The selection acceptance and the transverse-mass distribution of the
selected events depend strongly on $r_{\mathrm{inv}}$
(Table~\ref{tab:acceptance}, Fig.~\ref{fig:mtshapes}). The invisible
dark hadrons of the two jets carry transverse momenta that largely
balance: when the two jets lose equal fractions of their momentum the
missing momentum vanishes and $m_T$ reduces to the visible dijet mass,
of order $(1-r_{\mathrm{inv}})\,m_{Z'}$, and $m_T$ approaches $m_{Z'}$
only when one jet carries most of the invisible momentum. For
$m_{Z'}\geq5$~TeV the median of $m_T/m_{Z'}$ therefore moves down as the invisible fraction grows
(lower block of Table~\ref{tab:acceptance}; at 2~TeV the 200~GeV jet threshold keeps only the hardest part of the
mostly invisible showers and the medians are higher), while the
selection acceptance peaks at intermediate $r_{\mathrm{inv}}$, where
$p_T^{\mathrm{miss}}$ is large enough to pass the $R_T$ requirement
but the jets remain energetic.
The search window $m_T\in[0.7,1.3]\,m_{Z'}$ used for the counting
analysis and the windowed classifiers contains most of the
selected signal at $r_{\mathrm{inv}}=0.1$ and a fraction that decreases towards high $r_{\mathrm{inv}}$
(Table~\ref{tab:acceptance}; for $r_{\mathrm{inv}}\geq0.3$ the larger
values are at 2~TeV). Lowering the
window edge recovers part of this signal at high $r_{\mathrm{inv}}$ --
up to a factor 1.72 in counting significance at
$r_{\mathrm{inv}}\geq0.7$ (Sec.~\ref{sec:results}) -- but the fixed
window is kept for every point as a common definition, independent of
$r_{\mathrm{inv}}$, so that the high-$r_{\mathrm{inv}}$ reach quoted below is
lower than that of an $r_{\mathrm{inv}}$-dependent window; the loss of the mostly invisible showers is a genuine
feature of the transverse-mass signature.

\begin{table*}
\caption{Selection acceptance $A_{\rm sel}$ and in-window acceptance
$A_{\rm win}$ (selection times the fraction of selected events with
$m_T\in[0.7,1.3]\,m_{Z'}$), in \%, for every grid point
($A_{\rm sel}$ / $A_{\rm win}$). Statistical uncertainties are
$\pm0.1$--$0.2$ points. The lower block gives the median of $m_T/m_{Z'}$ of the selected signal (range over the masses
from 5~TeV, and the value at 2~TeV) and the fraction of the selected signal inside the window in \% (range over the mass grid).}
\label{tab:acceptance}
\centering
\begin{tabular}{lccccc}
\hline\noalign{\smallskip}
$m_{Z'}$ [TeV] & $r_{\mathrm{inv}}=0.1$ & 0.3 & 0.5 & 0.7 & 0.9 \\
\noalign{\smallskip}\hline\noalign{\smallskip}
2 & 6.4 / 5.0 & 14.5 / 9.3 & 13.6 / 6.7 & 7.0 / 2.6 & 1.6 / 0.6 \\ 
5 & 9.1 / 7.0 & 25.0 / 13.8 & 30.7 / 10.1 & 22.8 / 4.1 & 5.7 / 0.9 \\ 
10 & 9.6 / 7.5 & 28.3 / 15.2 & 39.2 / 10.9 & 35.1 / 4.0 & 11.5 / 0.8 \\ 
15 & 9.7 / 7.6 & 29.2 / 15.3 & 41.9 / 10.7 & 41.0 / 3.7 & 16.1 / 0.6 \\ 
20 & 9.6 / 7.6 & 29.2 / 15.4 & 42.9 / 10.7 & 43.8 / 3.6 & 19.5 / 0.6 \\ 
30 & 9.9 / 8.0 & 29.0 / 15.2 & 43.7 / 10.4 & 47.3 / 3.3 & 24.1 / 0.5 \\
\noalign{\smallskip}\hline\noalign{\smallskip}
Median $m_T/m_{Z'}$, $m_{Z'}\geq5$~TeV & 0.83 & 0.71--0.73 & 0.56--0.62 & 0.37--0.50 & 0.18--0.42 \\
Median $m_T/m_{Z'}$, 2~TeV & 0.84 & 0.78 & 0.72 & 0.68 & 0.80 \\
Selected signal in the window [\%] & 77--80 & 53--64 & 24--49 & 7--38 & 2--38 \\
\noalign{\smallskip}\hline
\end{tabular}
\end{table*}

Twenty observables enter the
analysis: eight event-level kinematic quantities ($m_T$, $R_T$,
$p_T^{\mathrm{miss}}$, $\min\Delta\phi$, and the $p_T$ and
masses of the two leading jets) and, for each of the two leading jets, six substructure
observables computed from all particle-flow objects within
$\Delta R<1.0$ of the jet axis (a cone around the axis and not the clustered constituents of
the $R=0.8$ jet): girth~\cite{Gallicchio:2013qgsub}, $p_TD$ and the Les Houches
angularity~\cite{Gras:2017lha}, the energy-correlation ratios $C_2$~\cite{Larkoski:2013ecf} and $D_2$~\cite{Larkoski:2014d2}
($\beta=1$, computed from the 40 hardest of these objects), and the constituent
multiplicity $n_{\rm const}$. The substructure inputs $p_TD$ and $C_2$
are also among the inputs of the CMS Wasserstein-normalized
autoencoder developed for semi-visible-jet tagging~\cite{CMS:2025wnae}. $N$-subjettiness ratios are not included.

\subsection{Machine-learning discriminants}
\label{sec:ml}
Gradient-boosted decision trees (XGBoost~\cite{Chen:2016xgb}; Table~\ref{tab:classifiers}) are trained to separate the
mixed-parameter signal (all 30 grid points, entering with unit event
weights and capped at $2\times10^{4}$ events per sample, so that every
point is represented with comparable weight -- the points of lowest
acceptance enter with their full selected sample,
Table~\ref{tab:acceptance}) from the weighted background sample
(QCD, electroweak and $W/Z$-radiation components with their physics
weights); at
training time the two classes are balanced to equal total weight,
preserving the physics weights within each class. In the windowed
trainings the two QCD estimates enter with the $N_{\rm eff}$ weights of
the counting analysis of that window (Sec.~\ref{sec:sensitivity}), so
that the background of each window is the one of Table~\ref{tab:reach}; the inclusive
training uses their equal-weight average.
Two configurations are used: an \emph{inclusive} training on all twenty
observables, and \emph{mass-windowed} trainings restricted to
$m_T\in[0.7,1.3]\,m_{Z'}$ per signal point, in which the energy-scale
observables ($m_T$, $p_T^{\mathrm{miss}}$, jet $p_T$) are removed so
that the classifier isolates shape and substructure information.
The inclusive configuration uses
stratified cross-validation evaluated on out-of-fold
predictions and independent trainings (seeds and fold assignments on the same events) whose spread is quoted as the
training uncertainty on the AUC -- it does not include the Monte Carlo sampling uncertainty of the event pools; the windowed
trainings use fewer and shallower trees
with the same class balancing, and require at least 200 signal and
200 background events in the window (Table~\ref{tab:classifiers} lists the settings of both configurations). Feature
attributions are computed with TreeExplainer SHAP
values~\cite{Lundberg:2017shap,Lundberg:2020tree}. For the windowed configuration each
grid point corresponds to a separately trained classifier. Its
attributions are evaluated out of fold: every event is attributed by a
model of the cross-validation that was not trained on it. The mean
absolute SHAP value of an observable is formed separately for the
signal events (unit weights) and for the background events (physics
weights), and the two class means are averaged with equal weight, so
that the evaluation sample has the same composition at every grid
point. The importance quoted for a point is the share of an observable
in the sum of these values over the sixteen observables, averaged over
the independent seeds; the migration map of
Sec.~\ref{sec:interpretation} is built exclusively from these
per-point windowed models, never from the inclusive training.

The choice of gradient-boosted trees over deep architectures is
deliberate. The analysis operates on a physics-motivated,
low-dimensional feature representation, for which tree ensembles
remain highly competitive; more importantly, TreeExplainer computes the SHAP values of a
tree ensemble exactly for its path-dependent value function~\cite{Lundberg:2020tree}, with the stability and speed
required to repeat the attribution consistently across thirty
independently trained windowed models, which is the backbone of the
interpretability programme of this work.
Deep-network approaches -- graph networks trained on
constituents~\cite{Bernreuther:2020vhm}, autoencoders trained on jet-substructure
observables for anomaly detection~\cite{Canelli:2021aps}, self-supervised constituent
representations~\cite{Favaro:2025pgz} and classifiers combining kinematic and substructure
representations~\cite{Avendano-Bernal:2026gax} -- are complementary and are not used here.

\section{Results}
\label{sec:results}

\subsection{Discrimination performance}
\label{sec:discrimination}
\begin{table*}
\caption{The two classifier configurations: settings (upper block, Sec.~\ref{sec:ml}) and discrimination performance (lower
block, Sec.~\ref{sec:discrimination}). The training spread is the spread of the AUC over the independent trainings; it does
not include the Monte Carlo sampling uncertainty of the event pools.}
\label{tab:classifiers}
\centering
\small
\setlength{\tabcolsep}{4pt}
\begin{tabular}{L{4.4cm}L{5.7cm}L{6.2cm}}
\hline\noalign{\smallskip}
 & Inclusive & Mass-windowed \\
\noalign{\smallskip}\hline\noalign{\smallskip}
Events & all selected events & $m_T\in[0.7,1.3]\,m_{Z'}$, one classifier per grid point \\
Observables & 20 & 16 (without $m_T$, $p_T^{\mathrm{miss}}$ and the jet $p_T$) \\
Trees, maximum depth & 300, 6 & 200, 5 \\
Learning rate & 0.1 & 0.1 \\
Subsample fraction & 0.8 & 0.8 \\
Column-subsample fraction & 0.8 & 1.0 \\
Cross-validation folds & 4 & 3 \\
Independent trainings & 8 & 4 \\
\noalign{\smallskip}\hline\noalign{\smallskip}
Events (effective background events) & 658\,694 (334) & 223--1146 effective background events per window \\
AUC, all grid points together & 0.9910 & -- \\
AUC of the single grid points & 0.942 at (2~TeV, 0.9) to 1.0000 at (30~TeV, 0.3) & 0.8264 at (30~TeV, 0.9) to 0.9918 at (15~TeV, 0.1) \\
Training spread of the AUC & $5\times10^{-4}$ & at most 0.0050 (median 0.0007) \\
\noalign{\smallskip}\hline
\end{tabular}
\end{table*}

\begin{figure}
\centering
\includegraphics[width=\columnwidth]{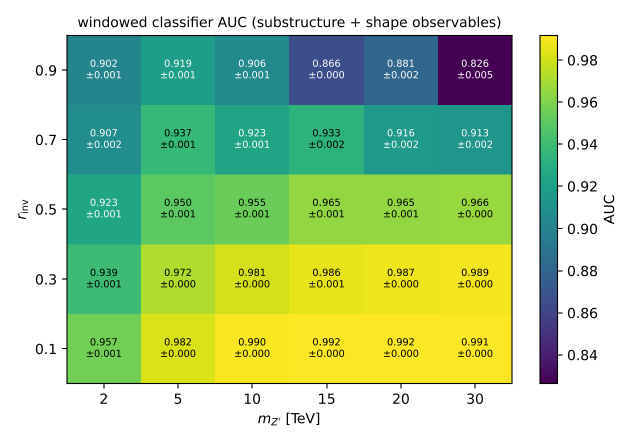}
\caption{Windowed classifier AUC across the $(m_{Z'},r_{\mathrm{inv}})$
plane, computed with substructure and shape observables only within
$m_T\in[0.7,1.3]\,m_{Z'}$ and physics-weighted backgrounds.
Each cell quotes the AUC with its spread over the four independent
windowed trainings (a training-stability measure, not the full
background-model uncertainty); every window holds at least
223 effective background events.}
\label{fig:aucmap}
\end{figure}

The inclusive classifier reaches ${\rm AUC}=0.9910$
(Table~\ref{tab:classifiers}, which also gives its training spread, the event numbers and the range of the per-point
values). It is dominated by the energy-scale
observables ($p_T^{\rm miss}$, $m_T$ and the jet $p_T$) and is
reported for completeness, since resonance-scale separation is
performed by the $m_T$ window and fit in the statistical analysis.
The physics content lies in the mass-windowed trainings, whose AUC
values across the plane are shown in Fig.~\ref{fig:aucmap}: they
range from 0.8264 to 0.9918, with a spread over the independent trainings that is small
compared with this range (Table~\ref{tab:classifiers}). Every window holds
at least 223 effective background events,
so no window is excluded for lack of statistics. The map has a
clear structure: along $r_{\mathrm{inv}}\leq0.3$ the AUC rises with
the mediator mass, the regime in which the constituent
multiplicity becomes the leading observable
(Sec.~\ref{sec:interpretation}), whereas at $r_{\mathrm{inv}}=0.9$ it
falls with the mass above 5~TeV, where the
in-window signal is the upper tail
of a transverse-mass distribution whose bulk lies below the window
(Fig.~\ref{fig:mtshapes}, Table~\ref{tab:reach}) and the kinematic shape
variables gain weight -- $R_T$ becomes the single observable with the largest share, while the
substructure observables remain necessary (Sec.~\ref{sec:interpretation}); the 30~TeV column therefore
spans the full range of the plane.

\subsection{Sensitivity projections}
\label{sec:sensitivity}
Sensitivity is evaluated from weighted $m_T$ spectra with a hybrid
background model: in 200-GeV bins, Monte Carlo counts are used in
every bin measured with a relative uncertainty below 30\%, and a
monotonicity-guarded functional fit describes the statistics-starved
tail. Above the 1.5~TeV fit threshold the logarithm of the binned
yield is fitted by weighted linear least squares with
$\ln B(x)=p_0+p_1\ln(1-x)+\sum_{k=1}^{n}c_k z^k$, where
$x=m_T/\sqrt{s}$ and $z=(\ln x-\mu)/\sigma$ standardizes $\ln x$
over the fitted bins; the order $n$ is the largest in $\{3,2,1\}$
for which the extrapolated tail falls monotonically ($n=3$ is
selected, 5 free parameters). The background-only fit
reproduces the simulated spectrum with a mild tension ($\chi^2/\mathrm{ndf}=185.3/140$, $p=0.00625$),
carried by the bin-to-bin fluctuations of the weighted QCD
samples, whose effect on the window backgrounds is bounded by the fit
variations of Sec.~\ref{sec:robustness}; by construction of the hybrid model the fit only affects
bins beyond the Monte Carlo coverage, which contribute at most
13\% of the window background. The fit chain applies the full analysis
selection to the total background model of Table~\ref{tab:reach}. Significances are computed in the Asimov
approximation~\cite{Cowan:2010js} and are expected local significances for a fixed mass and
$r_{\mathrm{inv}}$ hypothesis, without a correction for the number of hypotheses tested; the
integrated luminosity of
30~ab$^{-1}$ is the benchmark of the FCC-hh physics studies, which
exceeds the accelerator goal of about 20~ab$^{-1}$ per experiment and
assumes an at least partial combination of the two general-purpose
experiments~\cite{FCC:2019cdr}. Explicitly, for a window with expected signal
$S$, background $B$ and a correlated background uncertainty
$\sigma_B$, the significance is
\begin{equation}
\begin{split}
Z={}&\Bigl[2\Bigl((S{+}B)\ln\tfrac{(S+B)(B+\sigma_B^2)}{B^2+(S+B)\sigma_B^2}\\
&\quad-\tfrac{B^2}{\sigma_B^2}\ln\bigl(1+\tfrac{\sigma_B^2 S}{B(B+\sigma_B^2)}\bigr)\Bigr)\Bigr]^{1/2},
\end{split}
\label{eq:zasimov}
\end{equation}
which reduces to $Z_{\rm stat}=\sqrt{2[(S{+}B)\ln(1{+}S/B)-S]}$ for
$\sigma_B\to0$, the statistics-limited significance quoted as
$Z_{\rm stat}$ below; $Z_{3\%}$ denotes Eq.~(\ref{eq:zasimov}) with
$\sigma_B=0.03\,B$. Upper limits are median expected CL$_s$ limits~\cite{Cowan:2010js}: with the
background-only Asimov data set and the same on/off likelihood, the exclusion
test statistic $q_\mu$ is evaluated with the background profiled, and
$\mu_{95}$ solves $\sqrt{q_\mu}=1.96$ (CL$_s=0.05$ at the median, where
$1-p_b=0.5$); for $\sigma_B\to0$, $q_\mu=2[\mu S-B\ln(1+\mu S/B)]$. A point is
excluded when $\mu_{95}<1$; without systematic uncertainty this condition and
$Z_{\rm stat}>1.96$ classify every grid point
identically, so that the $Z=1.96$ contours of the figures mark the exclusion
boundary. Finally,
$\sigma\times\mathcal{B}$ limits follow as $\mu_{95}$ times the
benchmark cross section. Every Monte Carlo sample enters with
per-event weight $w=\sigma_c/N_c$ for unbiased slice $c$ (with $N_c$
generated events), or $\sigma_c\,w^{\rm gen}/\sum w^{\rm gen}$ for
the weighted samples; the two independent QCD estimates are combined
with $N_{\rm eff}$ weights in each window (and with equal weights for
the binned spectrum), the inclusive and sliced electroweak samples by
the window rule of Sec.~\ref{sec:simulation}, and $N_{\rm eff}$ is the
effective statistics defined there.
The expected signal in a window is
$S=\sigma\mathcal{B}k\,L\,A_{\rm win}$ with the in-window acceptance of
Table~\ref{tab:acceptance}. Two complementary evaluations are
performed on the same background model and selection: the
single-window counting analysis of Table~\ref{tab:reach}, which assumes a known
background, and a binned fit of the window and its sidebands with a profiled
background function (Table~\ref{tab:likefit}).

\begin{table*}
\caption{Final background model and reach per mass window
($m_T\in[0.7,1.3]\,m_{Z'}$; $r_{\mathrm{inv}}=0.5$ shown for $Z$).
$\sigma\mathcal{B}k$ is the on-shell benchmark signal cross section,
normalized to the per-mass NLO calculation of Table~\ref{tab:kfactor}
and multiplied by its on-shell fraction $f_{\rm on}$;
backgrounds are quoted as visible cross sections after the full
selection: the QCD multijet background $B_{\rm QCD}$ (two independent
estimates combined by $N_{\rm eff}$), the electroweak (EWK) and
$W/Z$-radiation components relative to it (Table~\ref{tab:ewk}), and
the total $B_{\rm tot}$, every component measured from simulation;
$Z$ from Eq.~(\ref{eq:zasimov}) at 30~ab$^{-1}$,
statistics only and with a 3\% correlated background uncertainty.}
\label{tab:reach}
\centering
\small
\setlength{\tabcolsep}{4pt}
\begin{tabular}{lcccccccc}
\hline\noalign{\smallskip}
$m_{Z'}$ [TeV] & $\sigma\mathcal{B}k$ [pb] & $B_{\rm QCD}$ [pb] & EWK/QCD & $W\!/\!Z$ rad./QCD & $B_{\rm tot}$ [pb] & $N_{\rm eff}^{\rm QCD}$ & $Z_{\rm stat}$ & $Z_{3\%}$ \\
\noalign{\smallskip}\hline\noalign{\smallskip}
2 & 25.8 & 70.1 & 35\% & 10\% & 101 & 356 & 946 & 0.571 \\ 
5 & 0.955 & 1.29 & 61\% & 34\% & 2.51 & 492 & 331 & 1.26 \\ 
10 & 0.0529 & 0.0576 & 54\% & 58\% & 0.122 & 472 & 89.9 & 1.56 \\ 
15 & 0.00687 & 0.00915 & 48\% & 52\% & 0.0182 & 405 & 29.7 & 1.33 \\ 
20 & 0.00122 & 0.00222 & 31\% & 47\% & 0.00394 & 366 & 11.3 & 1.08 \\ 
30 & $4.84\times10^{-5}$ & $2.16\times10^{-4}$ & 18\% & 42\% & $3.45\times10^{-4}$ & 472 & 1.48 & 0.460 \\
\noalign{\smallskip}\hline
\end{tabular}
\end{table*}

\begin{table*}
\caption{Sideband-constrained fit at 30~ab$^{-1}$: degree $n$ of the background function
selected on the simulated spectrum, calibrated $\chi^2$ probability $p_{\rm cal}$ of that fit,
and expected discovery significance per $r_{\mathrm{inv}}$ in two readings: $Z_{\rm fit}$, with
the degree fixed and the background parameters profiled, and $Z_{\rm adapt}$, with the degree
chosen on each data set and the residual bias with respect to the alternative families carried as
a nuisance. At 30~TeV the calibrated test does not reject the fit and no
point is excluded; these values depend on the pseudo-spectrum generator and on background that is
not simulated in the tail (see text).}
\label{tab:likefit}
\centering\small
\begin{tabular}{rcc|rrrrr|rrrrr}
\hline\noalign{\smallskip}
 & & & \multicolumn{5}{c|}{$Z_{\rm fit}$ (fixed degree)} & \multicolumn{5}{c}{$Z_{\rm adapt}$ (degree chosen on the data)} \\
$m_{Z'}$ [TeV] & $n$ & $p_{\rm cal}$ & 0.1 & 0.3 & 0.5 & 0.7 & 0.9 & 0.1 & 0.3 & 0.5 & 0.7 & 0.9 \\
\noalign{\smallskip}\hline\noalign{\smallskip}
2 & 2 & 0.28 & 486 & 667 & 340 & 83.4 & 31.0 & 276 & 347 & 169 & 51.4 & 28.0 \\
5 & 1 & 0.33 & 188 & 236 & 130 & 49.6 & 11.4 & 144 & 140 & 55.1 & 20.4 & 9.53 \\
10 & 1 & 0.84 & 54.0 & 69.4 & 38.2 & 12.9 & 4.18 & 35.7 & 43.2 & 23.3 & 7.29 & 3.64 \\
15 & 1 & 0.95 & 20.1 & 24.7 & 12.5 & 3.97 & 1.29 & 13.1 & 15.3 & 7.91 & 2.64 & 1.19 \\
20 & 1 & 0.98 & 7.76 & 9.32 & 4.49 & 1.43 & 0.41 & 5.64 & 6.20 & 2.63 & 0.95 & 0.40 \\
30 & 1 & 0.53 & 1.12 & 1.27 & 0.56 & 0.15 & 0.052 & 0.81 & 0.76 & 0.33 & 0.12 & 0.051 \\
\noalign{\smallskip}\hline
\end{tabular}
\end{table*}

\begin{table}
\caption{Expected reach at 30~ab$^{-1}$ per mediator mass: range of the counting significance $Z_{\rm stat}$ over the five
invisible fractions (lowest at $r_{\mathrm{inv}}=0.9$, highest at $r_{\mathrm{inv}}=0.3$), and the invisible fractions that are
excluded at 95\% CL and that reach an expected local significance of $5\sigma$, in the single-window counting analysis (exactly
known background) and in the sideband fit at fixed degree. The last row gives the numbers of grid points.}
\label{tab:reachsum}
\centering
\small
\setlength{\tabcolsep}{3.5pt}
\begin{tabular}{rccccc}
\hline\noalign{\smallskip}
$m_{Z'}$ & & \multicolumn{2}{c}{Counting} & \multicolumn{2}{c}{Sideband fit} \\
{}[TeV] & $Z_{\rm stat}$ & excluded & $5\sigma$ & excluded & $5\sigma$ \\
\noalign{\smallskip}\hline\noalign{\smallskip}
2 & 85--1300 & all & all & all & all \\
5 & 30--451 & all & all & all & all \\
10 & 6.4--125 & all & all & all & $\leq0.7$ \\
15 & 1.7--42 & $\leq0.7$ & $\leq0.7$ & $\leq0.7$ & $\leq0.5$ \\
20 & 0.59--16 & $\leq0.7$ & $\leq0.5$ & $\leq0.5$ & $\leq0.3$ \\
30 & 0.067--2.2 & 0.3 only & none & none & none \\
\noalign{\smallskip}\hline\noalign{\smallskip}
\multicolumn{2}{l}{Grid points (of 30)} & 24 & 22 & 22 & 19 \\
\noalign{\smallskip}\hline
\end{tabular}
\end{table}

\begin{figure}
\centering
\includegraphics[width=\columnwidth]{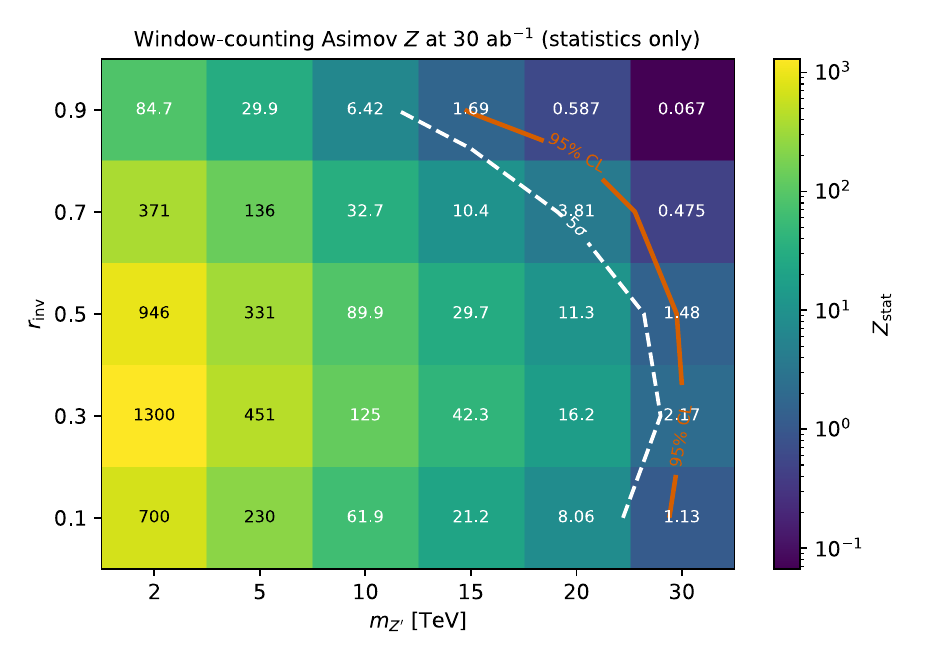}
\caption{Direct-simulation counting Asimov significance across the
$(m_{Z'},r_{\mathrm{inv}})$ plane at 30~ab$^{-1}$ ($Z_{\rm stat}$ of
the counting analysis at every grid point; Table~\ref{tab:reach}
lists the $r_{\mathrm{inv}}=0.5$ row). The solid contour
marks the 95\% CL exclusion boundary ($Z=1.96$), which enters the
plane at high $r_{\mathrm{inv}}$ and at the highest mass: the mostly
invisible showers of $r_{\mathrm{inv}}=0.9$ fall below $Z=1.96$ above
10~TeV and those of $r_{\mathrm{inv}}=0.7$ at 30~TeV, because their
transverse mass lies largely below the search window
(Sec.~\ref{sec:selection}), and at 30~TeV only
$r_{\mathrm{inv}}=0.3$ remains excluded. The
dashed contour marks the $5\sigma$ discovery boundary. Both are
interpolated between the sampled grid points. For reference, the
corresponding LHC searches exclude $m_{Z'}$ up to 5.1~TeV (CMS, same
coupling)~\cite{CMS:2021dzg} and 3.2~TeV
(ATLAS)~\cite{ATLAS:2025svj}.}
\label{fig:contour}
\end{figure}

The counting significances decrease with the mediator mass and, at
each mass, vary by more than an order of magnitude with
$r_{\mathrm{inv}}$ through the in-window signal yield
(Fig.~\ref{fig:contour}, Table~\ref{tab:reachsum}), the lowest value at every mass being the
$r_{\mathrm{inv}}=0.9$ point and the highest
$r_{\mathrm{inv}}=0.3$. Consequently 24 of the 30
grid points are excluded at 95\% CL at 30~ab$^{-1}$: every point at
2, 5 and 10~TeV and, at 30~TeV, only
$r_{\mathrm{inv}}=0.3$
($Z_{\rm stat}=2.17$, the largest 30~TeV value). This last exclusion is
marginal: its expected limit, $\mu_{95}=0.90$, becomes 0.99 when the
$m_T$ tails of the samples without events in the 30~TeV window are extrapolated into it
and 1.00--1.04 when the low-$\hat p_T$ $t\bar t$ estimates are included,
and the sideband fit excludes no
30~TeV point. The
counting $5\sigma$ discovery reach for an exactly known background covers 22 points
(Table~\ref{tab:reachsum}); no 30~TeV
point reaches $5\sigma$ in the window counting. The
sideband-extrapolation test of Sec.~\ref{sec:robustness} shows that
from 10~TeV upwards the counting values rest on background-shape
knowledge beyond what the simulated sidebands provide. The 30~TeV
points also carry the largest signal-normalization uncertainty: the
$\pm38\%$ uncertainty of the on-shell NLO cross section
(PDF and scale in quadrature), dominated by the large-$x$ PDFs
(Table~\ref{tab:kfactor}), moves the statistics-only counting
significance at $r_{\mathrm{inv}}=0.5$ between $0.62\times$ and
$1.38\times$ its central value of 1.48. A scan of the lower
window edge between $0.4$ and $0.9\,m_{Z'}$ on the binned spectrum
(statistics only) changes the counting significance by at most a
factor 1.29 for $r_{\mathrm{inv}}\leq0.5$, where
the fixed window is close to optimal, and by up to a factor
1.72 for $r_{\mathrm{inv}}\geq0.7$; an
$r_{\mathrm{inv}}$-dependent window would therefore recover part of
the high-$r_{\mathrm{inv}}$ sensitivity, at the price of a
model-dependent window definition; the fixed window is used throughout.

\begin{figure*}
\centering
\includegraphics[width=0.92\textwidth]{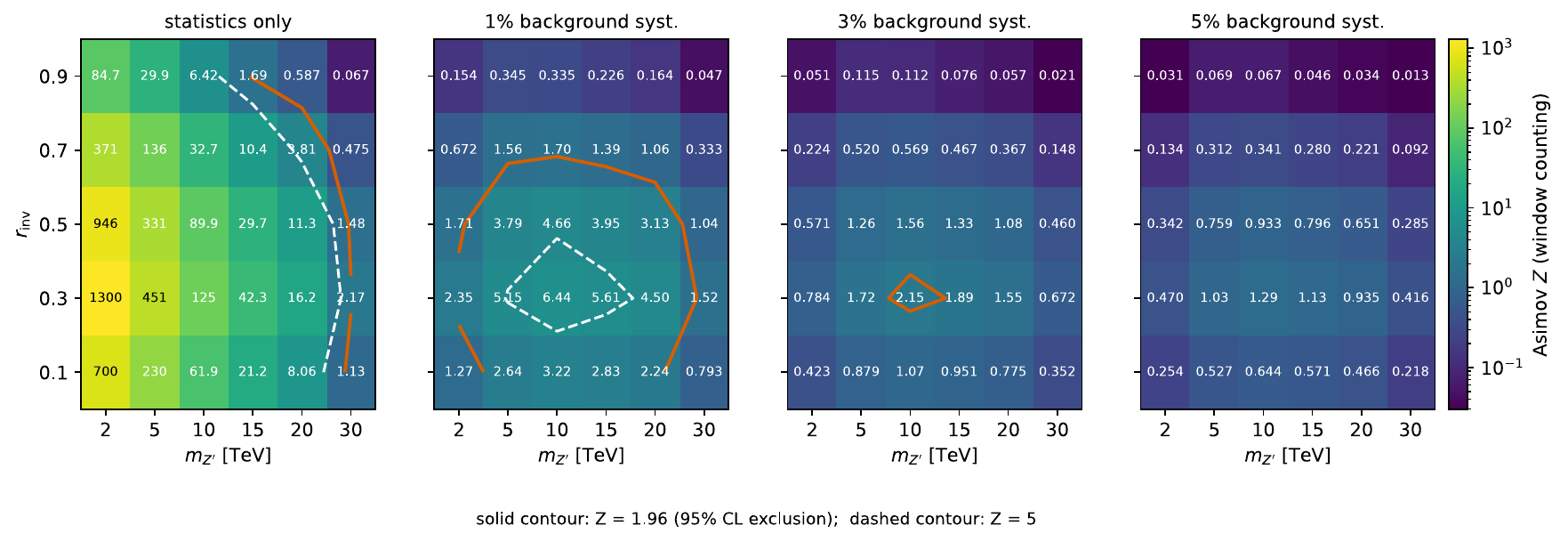}
\caption{Window-counting Asimov significance across the plane for four
background systematic scenarios (none, 1\%, 3\%, 5\%, treated as a
correlated uncertainty on the window background); solid contours mark
$Z=1.96$ and dashed contours $Z=5$. The low-mass, high-$Z$ region
saturates under systematics, and with a 3\% uncertainty no point
retains $Z>5$.}
\label{fig:zsyst}
\end{figure*}

The impact of background systematic uncertainties is assessed by
recomputing the Asimov significance with a correlated background
uncertainty of 1\%, 3\% and 5\% in the profiled
form~\cite{Cowan:2010js} (Fig.~\ref{fig:zsyst}). Treated as an unconstrained normalization uncertainty on a
single-window counting experiment, a 3\% background systematic
reduces the significance to $Z_{3\%}\leq2.15$ everywhere
(Fig.~\ref{fig:zsyst};
Table~\ref{tab:reach} lists the $r_{\mathrm{inv}}=0.5$ row): with $S/B$ between 0.015 and
0.047 for $r_{\mathrm{inv}}=0.5$, every point becomes
systematics-dominated, a 95\% CL exclusion survives only at
(10~TeV, 0.3) and no point
retains a $5\sigma$ excess. The 3\% scenario is a normalization
benchmark rather than an upper bound: in a resonance search the
background normalization is constrained by the $m_T$ sidebands,
while uncertainties not included here -- the jet energy scale and
resolution, the $p_T^{\mathrm{miss}}$ scale and the substructure
modelling under pileup -- act on the shapes and on the acceptance.
The statistics-limited values, in turn, assume an exactly known background:
with $\sigma_B$ equal to the Monte Carlo statistical
uncertainty of the window background (3.0--6.7\%), Eq.~(\ref{eq:zasimov}) gives at most
$Z=1.75$ over the plane. The significances of Table~\ref{tab:reach} are therefore
sensitivities for an ideally known background; the joint fit of the signal region and
the sidebands described next replaces that assumption by the
assumption that the background follows a smooth functional family.

\paragraph{Sideband-constrained fit.}
For each mass the $m_T$ spectrum is binned in 100-GeV bins, so that
the window is a union of bins, over $0.5<m_T/m_{Z'}<2$. The background
estimate is the one of the counting analysis (the two QCD estimates
combined with the $N_{\rm eff}$ weights of the window, applied to the
whole spectrum); its window sums reproduce
the $B_{\rm tot}$ column of Table~\ref{tab:reach}. The background is described by
$\ln f=p_0+p_1\ln(1-x)+\sum_{k=1}^{n}p_{k+1}z^k$, with $x=m_T/\sqrt{s}$, $z$ the
standardized $\ln x$ and $n$ the degree, fitted to the simulated spectrum with variances
given by the fitted yield times the locally averaged event weight. The degree is the lowest
one that passes three tests fixed before the results were inspected: the goodness of fit, the gain of the next degree, and the absence of
a spurious signal for each of the five signal templates. This gives $n=2$ at 2~TeV
and $n=1$ from 5 to 30~TeV.
Because the simulated spectra consist of weighted events, the $\chi^2$ of these fits does
not follow the asymptotic distribution; its probability is calibrated with pseudo-spectra
that are centred on the fitted function and keep the weight structure of the simulation
(Table~\ref{tab:likefit}). At 30~TeV the $\chi^2$ is driven by a
single simulated $t\bar t$ event beyond the
window; the event is kept, and the calibrated test does not reject the fit. At 15 and 20~TeV the
calibrated probabilities are high: the test has little power in the sparsely populated tails,
and the result is the absence of evidence against the function, not its validation at a given
precision. Asimov data sets are built from the
fitted function. The statistical model is a product of Poisson terms over the bins of the fit
range with expectations $\mu s_i+f_i$, where $s_i$ is the benchmark signal template over the
whole range,
$f_i$ the background function with unconstrained parameters and $\mu$ an unbounded signal
strength; $Z_{\rm fit}=\sqrt{q_0}$ is evaluated on the Asimov data set with $\mu=1$, and
$\mu_{95}$ solves $\sqrt{q_\mu}=1.96$ on the background-only one~\cite{Cowan:2010js}.
With the background parameters profiled, the discovery
significance is
0.22--0.96 of the counting value up to 20~TeV
(Table~\ref{tab:likefit}): the ratio is highest at
$r_{\mathrm{inv}}=0.1$, where the signal is a narrow peak, and lowest at
$r_{\mathrm{inv}}=0.5$--$0.7$, where the broad signal is partly
absorbed by the background function. The fit reaches $5\sigma$ at
19 points (Table~\ref{tab:reachsum}), up to 20~TeV for
$r_{\mathrm{inv}}\leq0.3$, and these points stay above $5\sigma$ when the fit range is
varied. The median expected CL$_s$ limit of the same fit excludes
22 points at 95\% CL (Table~\ref{tab:reachsum}), up to 20~TeV for
$r_{\mathrm{inv}}\leq0.5$; no 30~TeV point is excluded. These numbers
are the expected reach if the functional family, at the degree selected on the simulation,
describes the true background. If the degree is chosen on each
data set and the residual bias with respect to the alternative families is carried as a
nuisance, the same points remain, with significances of
0.41--0.99 of the fixed-degree values up to 20~TeV (Table~\ref{tab:likefit}).
If the degree is kept fixed and the difference between the families
fitted to the simulation is carried as a nuisance, 3--6 points
reach $5\sigma$ and 8--13 are excluded, depending on the
families admitted. The simulation tests the premise only to its own
statistical precision: with the Monte Carlo uncertainty of a signal-plus-background fit
to the simulated spectra carried as a
nuisance no point reaches $5\sigma$. For the 19 points a $5\sigma$ claim tolerates a
bias of the background shape of 0.030--1.31\% of the window background,
whereas the simulation tests it to 2.4--11.5\%. A spurious signal of the size of the benchmark signal is
therefore not excluded by the simulated samples at any mass, and the
validation of the background function at the required precision is
left to data control regions.

\begin{figure}
\centering
\includegraphics[width=\columnwidth]{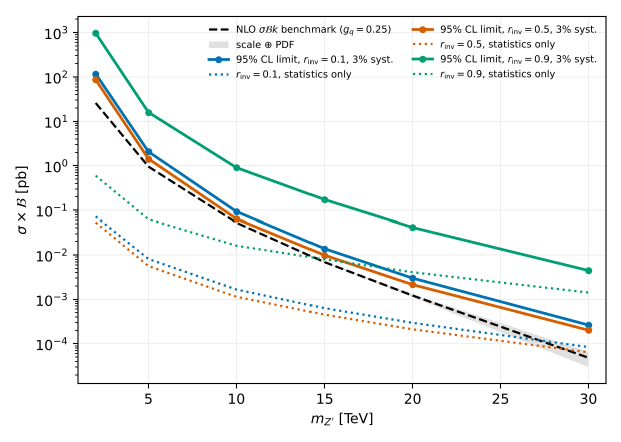}
\caption{95\% CL upper limits on $\sigma\times\mathcal{B}$ of the single-window counting model for
three representative $r_{\mathrm{inv}}$ values with a 3\% background
systematic (solid; dotted: statistics only), compared with the
on-shell NLO benchmark prediction (Table~\ref{tab:kfactor}) with the
band of the scale~$\oplus$~PDF uncertainty of the on-shell cross
section (dashed line and shaded band; $\pm38\%$ at 30~TeV,
Table~\ref{tab:kfactor}). Points where the
theory curve exceeds the limit are excluded.}
\label{fig:sigmalim}
\end{figure}

\begin{figure}
\centering
\includegraphics[width=\columnwidth]{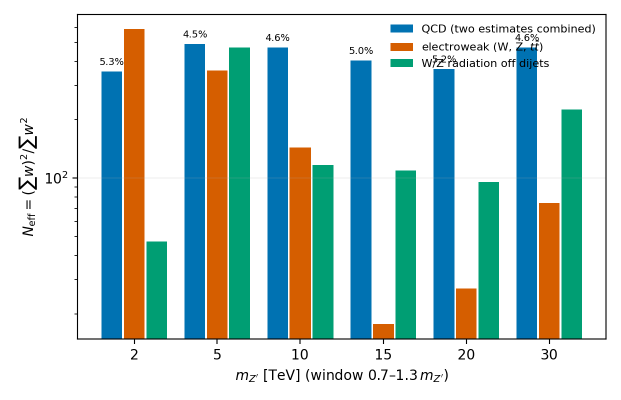}
\caption{Effective statistics $N_{\rm eff}$ of the three background
components in each signal window; the labels give the relative
statistical precision $1/\sqrt{N_{\rm eff}}$ of the combined QCD
estimate. Every window background is measured directly from
simulation.}
\label{fig:neffev}
\end{figure}

The classifier
selection is the handle that can move the high-mass frontier out of
this systematics-limited regime by raising $S/B$
(Sec.~\ref{sec:classsel}). The 95\% CL upper limits on $\sigma\times\mathcal{B}$ of
Fig.~\ref{fig:sigmalim}, shown
against the NLO benchmark prediction and its scale~$\oplus$~PDF
uncertainty band, are those of the
single-window counting model, without and with the 3\% normalization uncertainty, as are the coupling limits given below. The
window backgrounds are measured directly from simulation; the effective statistics of the three components in the
six windows are given in Tables~\ref{tab:reach} and~\ref{tab:ewk} and in Fig.~\ref{fig:neffev}.
The counting
values of Table~\ref{tab:reach} hold for a background known exactly;
the fit values of Table~\ref{tab:likefit} assume instead that the background follows the fitted functional family. The electroweak and the $W/Z$-radiation components relative to the QCD
background are given in Table~\ref{tab:reach}; QCD
multijet production is between 47--69\% of the total.

\begin{table*}
\caption{Electroweak and $W/Z$-radiation backgrounds per window
(visible cross sections in the unit given per row, with their
statistical uncertainties).
The electroweak columns use the inclusive samples in the 2~TeV window
and the $\hat p_T$ slices from 5~TeV upwards (Sec.~\ref{sec:simulation});
``low $\hat p_T$'' is the share of the electroweak total supplied by
the 200--1000~GeV slices in that window, with the number of simulated events of these slices in brackets. The
$W/Z$-radiation column is the shower-emission component in QCD
dijet events above $\hat p_T=400$~GeV (the 400--700~GeV slice enters
the 2~TeV window only). The $N_{\rm eff}$ columns give
the effective statistics of the EWK total and of the $W/Z$-radiation
sample.}
\label{tab:ewk}
\centering
\small
\setlength{\tabcolsep}{3.5pt}
\begin{tabular}{llcccccccc}
\hline\noalign{\smallskip}
$m_{Z'}$ [TeV] & unit & $Z(\nu\nu)$+j & $W(\ell\nu)$+j & $t\bar t$ & EWK total & low $\hat p_T$ [\%] & $N_{\rm eff}^{\rm EWK}$ & $W/Z$ radiation & $N_{\rm eff}^{W/Z}$ \\
\noalign{\smallskip}\hline\noalign{\smallskip}
2 & pb & $0.47\pm0.04$ & $5.6\pm0.3$ & $18.1\pm1.0$ & $24.2\pm1.0$ & -- & 587 & $6.8\pm1.0$ & 47 \\
5 & $10^{-2}$~pb & $2.65\pm0.09$ & $26.2\pm0.4$ & $50\pm4$ & $78\pm4$ & 23 (193) & 360 & $43\pm2$ & 472 \\
10 & $10^{-3}$~pb & $1.65\pm0.09$ & $14.4\pm0.3$ & $15\pm3$ & $31\pm3$ & 14 (5) & 144 & $33\pm3$ & 117 \\
15 & $10^{-4}$~pb & $2.15\pm0.20$ & $19.6\pm0.5$ & $22\pm10$ & $44\pm10$ & 23 (1) & 18 & $47\pm5$ & 109 \\
20 & $10^{-5}$~pb & $4.0\pm0.2$ & $35.7\pm0.8$ & $29\pm13$ & $69\pm13$ & 0 (0) & 27 & $103\pm11$ & 96 \\
30 & $10^{-6}$~pb & $2.23\pm0.07$ & $24.3\pm1.4$ & $12\pm4$ & $38\pm4$ & 0 (0) & 75 & $91\pm6$ & 226 \\
\noalign{\smallskip}\hline
\end{tabular}
\end{table*}

\begin{figure}
\centering
\includegraphics[width=\columnwidth]{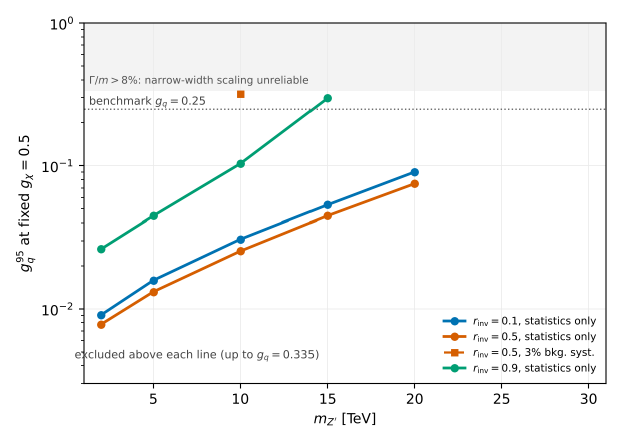}
\caption{Excluded quark coupling $g_q^{95}$ as a function of $m_{Z'}$
at fixed $g_{\chi}=0.5$, obtained by rescaling the benchmark signal
rate with the narrow-width coupling dependence of the four-flavour
dark sector (see text); the region
above each line is excluded. The limits are those of the single-window counting model. Solid: statistics-limited analysis for
three $r_{\mathrm{inv}}$ values; squares: 3\% correlated background
systematic. Both are drawn only where $g_q^{95}<0.335$
($\Gamma/m<8\%$; the shaded region above lies outside the validity of the
narrow-width recast), and the exclusion above each line holds up to that
boundary only. With the 3\% systematic an exclusion inside the validity range
exists at 5 grid points ((5~TeV, 0.3), (10~TeV, 0.3), (10~TeV, 0.5), (15~TeV, 0.3), (20~TeV, 0.3)).}
\label{fig:gqlim}
\end{figure}

The $\sigma\times\mathcal{B}$ limits are recast into the coupling
plane at fixed $g_{\chi}=0.5$ (Fig.~\ref{fig:gqlim}). In the
narrow-width approximation the signal rate scales as
$\sigma\mathcal{B}(g_q)/\sigma\mathcal{B}(0.25)=(g_q/0.25)^2\,
\Gamma_{\rm tot}(0.25)/\Gamma_{\rm tot}(g_q)$ with
$\Gamma_{\rm tot}\propto18g_q^2+N_c^{\mathrm{dark}}n_f^{\mathrm{dark}}g_{\chi}^2
=18g_q^2+1$ (Sec.~\ref{sec:model}), so that raising $g_q$
above the benchmark buys at most a factor $1.89$ -- the dark
branching fraction falls as $1/g_q^2$ -- while the acceptance, which
depends only on the resonance shape, is taken as unchanged for the
narrower resonances below the benchmark coupling. The recast is
quoted only for $g_q^{95}<0.335$ ($\Gamma/m<8\%$), where the
narrow-width scaling and the on-shell normalization hold. In the
statistics-limited analysis the excluded quark coupling at
$r_{\mathrm{inv}}=0.5$ ranges from
$g_q^{95}\simeq0.0078$ at 2~TeV to 0.0749 at
20~TeV; at 30~TeV the recast stays within its
validity range only at $r_{\mathrm{inv}}=0.3$
($g_q^{95}\simeq0.227$), while the
$r_{\mathrm{inv}}={}$0.1 and 0.5 solutions lie above
0.335 and are not quoted. With the
3\% background systematic an exclusion within the narrow-width
validity range survives at 5 points, at
$g_q^{95}\simeq{}$0.22--0.32 (the points are listed in the caption of Fig.~\ref{fig:gqlim}), while elsewhere
the required signal strength exceeds the saturation ceiling.

\subsection{Classifier selection}
\label{sec:classsel}
To quantify the classifier's contribution beyond the $m_T$ window,
the windowed discriminant of Sec.~\ref{sec:ml} is deployed as an
event selection on the final background model
(Table~\ref{tab:bdt}), at working points of 70\% (primary) and 50\%
signal efficiency defined on the out-of-fold signal scores. The
surviving background is estimated from the simulated events that pass
the cut, with the relative statistical uncertainty
$1/\sqrt{N_{\rm eff}}$ of the surviving weighted sample, and the
post-cut $m_T$ spectrum is compared with the pre-cut shape in six bins
across the window wherever the surviving statistics allow a test; no
functional-form fit is attempted after the cut, so the classifier
selection is evaluated as a counting experiment. Two significances are
quoted after the cut: $Z_{3\%}$, with the same 3\%
background-normalization uncertainty as the pre-cut counting
experiment, which isolates the effect of the improved $S/B$, and
$Z_{\rm MC}$, which adds in quadrature the statistical uncertainty of
the surviving simulated background and therefore measures what the
present simulation alone can establish.

\begin{table}
\caption{Windowed-classifier selection applied to the final background
model at the three reference points: background rejection in the $m_T$
window at fixed signal efficiency $\varepsilon_S$, with the statistical
uncertainty $1/\sqrt{N_{\rm eff}}$ of the surviving background; the
post-cut effective statistics $N_{\rm eff}$ and $S/B$; and the
post-cut significance with the 3\% normalization uncertainty
($Z_{3\%}$) and with the statistical uncertainty of the surviving
simulated background added ($Z_{\rm MC}$). Before the cut
$S/B=0.024$, 0.066 and 0.015 and
$Z_{3\%}=0.78$, 2.15 and
0.46 at the three points.}
\label{tab:bdt}
\centering
\small
\setlength{\tabcolsep}{2pt}
\begin{tabular}{lcccccc}
\hline\noalign{\smallskip}
Point & $\varepsilon_S$ & Rejection & $N_{\rm eff}$ & $S/B$ & $Z_{3\%}$ & $Z_{\rm MC}$ \\
\noalign{\smallskip}\hline\noalign{\smallskip}
(2~TeV, 0.3) & 0.7 & $22 \pm 4$ & 40 & 0.37 & 11.1 & 2.1 \\
 & 0.5 & $45 \pm 10$ & 21 & 0.53 & 15.3 & 2.1 \\
(10~TeV, 0.3) & 0.7 & $(3.7 \pm 0.9)\times10^{2}$ & 17 & 17 & 171 & 21 \\
 & 0.5 & $(2.0 \pm 1.1)\times10^{3}$ & 3 & 64 & 322 & 20 \\
(30~TeV, 0.5) & 0.7 & $61 \pm 18$ & 11 & 0.62 & 6.84 & 1.7 \\
 & 0.5 & $(6.0 \pm 2.5)\times10^{2}$ & 5 & 4.3 & 12.5 & 4.9 \\
\noalign{\smallskip}\hline
\end{tabular}
\end{table}

Table~\ref{tab:bdt} shows the windowed classifier deployed as an
event selection at the three reference points, (2~TeV, 0.3), (10~TeV, 0.3) and
(30~TeV, 0.5). At
$\varepsilon_S=0.7$ the in-window background is reduced by factors
of 22 to 365 and $S/B$ rises accordingly. The surviving background corresponds to
only 11 to 40 effective simulated events, which sets the
statistical uncertainties of
the rejection factors and limits the sculpting test: at (2~TeV, 0.3)
no sculpting of the $m_T$ shape is resolved, while at the two other
points the shape is not tested. The consequences for
the sensitivity differ by regime. At 10~TeV and above with
$r_{\mathrm{inv}}\leq0.3$ the
selection leaves a signal-dominated sample ($S/B\geq10$ at these points),
so that the significance is far less sensitive to the precision
of the simulated background. The surviving simulated
background at these points is, however, only
1--17 effective events,
so their rejection factors
and $Z_{\rm MC}$ values are not used quantitatively; the statement
that survives is that $S/B$ would remain above
1.0 even if the true background were ten
times the simulated one. At (30~TeV, 0.5) the selection raises the
statistics-only significance from 1.48 to 7.43 and
$Z_{3\%}$ above 5 (Table~\ref{tab:bdt}), but the post-cut $S/B$
is not large enough to make the result independent of the background
knowledge: $5\sigma$ requires the post-cut background to be known to
8\%, and with the present simulated
statistics $Z_{\rm MC}=1.7$.
At 2~TeV the gain in $S/B$ (Table~\ref{tab:bdt})
is not sufficient: a
$5\sigma$ observation would require the background after the cut to be determined to
7\%, which a simulation-based estimate cannot
provide and which would have to
come from data control regions. Across the plane, the selection at
$\varepsilon_S=0.7$ raises $Z_{3\%}$ above 5 at
21 of the 30 points -- none reaches it before
the cut (Sec.~\ref{sec:sensitivity}); at
10 of them at least 20 effective simulated
background events survive, the threshold below which the Gaussian
$1/\sqrt{N_{\rm eff}}$ treatment of the surviving background is not
reliable, while the remaining 11
rest on fewer surviving events. With the statistical
uncertainty of the surviving simulated background included,
$Z_{\rm MC}\geq5$ holds at 12 points,
4 of them
with at least 20 surviving effective
events. This is a statement about the present simulation
and not a guarantee of a discovery: background that is not simulated in the tails
and the dependence of the rejection on the modelling of the soft jet
constituents (below) are not included. The 50\% working
point (Table~\ref{tab:bdt}) is listed to show the trend with the
working point and is not used for any conclusion. As a reference for
the multivariate selection, a one-sided cut on the single most
discriminating observable of each window at the same signal efficiency rejects the background by
factors of 4--32 across the plane,
below the classifier at every point.

Two checks qualify these numbers. First, at the three reference
points the rejection rests largely on the two $p_TD$ values and the two constituent
multiplicities: a classifier retrained without them keeps 36\%, 2.6\% and
15\% of the rejection factor. Second, the working point of the fixed classifier
does not transfer to a different definition of the jet constituents: a constituent threshold
of 1~GeV lowers the signal and the background efficiency, and 30 additional soft particles per jet
raise the background efficiency by factors of 1.9--10.5. The $Z_{3\%}$ values after the selection
therefore hold for a classifier that is trained and calibrated in the conditions in which it
is applied; retraining on the modified observables largely restores the rejection.
These variations are proxies and not a simulation of pileup: how much of the soft-constituent
information survives in FCC-hh conditions is not shown here.

\section{Interpretation: where the information lives}
\label{sec:interpretation}
\begin{figure*}
\centering
\includegraphics[width=0.95\textwidth]{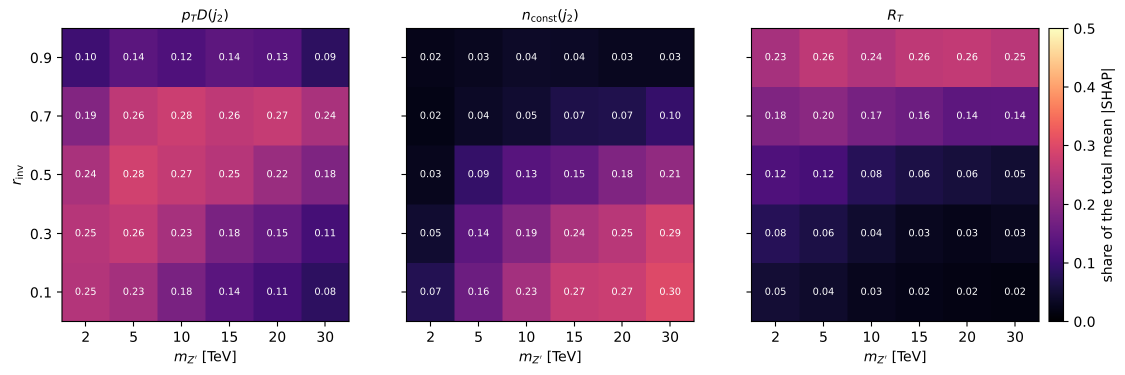}
\caption{Relative SHAP weight (share of the total mean absolute SHAP
value of the sixteen observables; out-of-fold events, equal-weight
average of the signal and background means) of the
three observables that organise the plane -- the subleading-jet
$p_TD$, the subleading-jet constituent multiplicity and $R_T$ -- at
each grid point of the windowed classifier; the continuous shares
expose how close the competing observables are, rather than only
which one wins.}
\label{fig:shapmap}
\end{figure*}

The windowed SHAP attributions are read as a map of the
discriminating information across the parameter plane. Three
observables lead at least one of the thirty windowed classifiers:
the subleading-jet $p_TD$ at 16 grid points, the
subleading-jet constituent multiplicity $n_{\rm const}(j_2)$ at
8, and $R_T$ at the remaining
6, the six points with $r_{\mathrm{inv}}=0.9$ (Table~\ref{tab:shapsummary}).
Figure~\ref{fig:shapmap} shows, at each point, the share of
the total attribution carried by these three observables.

\begin{table*}
\caption{Windowed SHAP attributions: the observables that lead at least one of the thirty windowed classifiers, and the shares
of the total attribution (share of the summed mean absolute SHAP values of the sixteen observables) carried by single
observables and by classes of observables.}
\label{tab:shapsummary}
\centering
\small
\setlength{\tabcolsep}{4pt}
\begin{tabular}{L{4.3cm}L{4.1cm}L{7.6cm}}
\hline\noalign{\smallskip}
Observable(s) & Leading observable at & Share of the total attribution \\
\noalign{\smallskip}\hline\noalign{\smallskip}
$p_TD(j_2)$ & 16 grid points & up to 0.28 at (5~TeV, 0.5) \\
$n_{\rm const}(j_2)$ & 8 grid points$^{a}$ & 0.07 at (2~TeV, 0.1), 0.30 at (30~TeV, 0.1) \\
$n_{\rm const}(j_1)$ and $n_{\rm const}(j_2)$ together & & 0.48--0.56 at (30~TeV, 0.1--0.3) \\
$R_T$ & 6 grid points ($r_{\mathrm{inv}}=0.9$) & at most 0.08 for $r_{\mathrm{inv}}\leq0.3$; 0.23--0.26 at $r_{\mathrm{inv}}=0.9$ \\
$R_T$ and $\min\Delta\phi$ together & & 0.46 at (2~TeV, 0.9) \\
Substructure observables as a class & & 71--88\% for $r_{\mathrm{inv}}\leq0.5$; 47--59\% at $r_{\mathrm{inv}}=0.9$ \\
Jet girth; jet masses & never & at most 0.09; 0.09 \\
\noalign{\smallskip}\hline\noalign{\smallskip}
\multicolumn{3}{L{16.4cm}}{$^{a}$ (10~TeV, 0.1), (15~TeV, 0.1), (15~TeV, 0.3), (20~TeV, 0.1), (20~TeV, 0.3), (30~TeV, 0.1), (30~TeV, 0.3) and (30~TeV, 0.5).}
\end{tabular}
\end{table*}

Three regimes emerge (Table~\ref{tab:shapsummary}). At low mass for $r_{\mathrm{inv}}\leq0.7$, and
at $r_{\mathrm{inv}}=0.5$--$0.7$ up to 20~TeV, the
dispersion of the constituent transverse momenta, $p_TD(j_2)$, is
the leading observable. Towards low
$r_{\mathrm{inv}}$ and high mass the constituent multiplicity takes
over: the share of $n_{\rm const}(j_2)$ is several times larger
at (30~TeV, 0.1) than at (2~TeV, 0.1), and the two
multiplicities together carry about half of the total weight at
(30~TeV, 0.1--0.3), where the windowed AUC is also highest
(Fig.~\ref{fig:aucmap}). We attribute this to the higher hadron
multiplicity expected from a dark shower that is almost fully
visible, a contrast that would grow with the jet energy; the
attribution is not tested at generator level here. Towards high
$r_{\mathrm{inv}}$ the signature becomes missing-momentum driven: the
share of $R_T$ rises from $r_{\mathrm{inv}}\leq0.3$ to
$r_{\mathrm{inv}}=0.9$, and the substructure observables as a class carry
most of the attribution for
$r_{\mathrm{inv}}\leq0.5$ and about half of it at
$r_{\mathrm{inv}}=0.9$, the regime of the lowest AUC values and of the
transverse-mass migration below the window
(Sec.~\ref{sec:selection}). The jet girth and the jet masses never
lead. At 29 of the 30 grid points the subleading jet carries
more attribution than the leading jet (median ratio
1.6 of the summed shares; the exception is
(30~TeV, 0.9)). We attribute this
asymmetry to the subleading jet being, in signal events,
preferentially the jet that lost the larger fraction of its momentum
to invisible dark hadrons -- so that its visible substructure is the
most distinctive -- whereas the two leading jets of a QCD dijet event differ only through the
$p_T$ ordering, their quark/gluon composition and the selection; these
differences are an alternative source of an
asymmetry of the same sign, and neither explanation is tested here.

Such a parameter-dependent map extends the observable-level
analyses of Refs.~\cite{Kar:2020bws,Cohen:2020afv,Faucett:2022zie} to FCC-hh
kinematics (see also the substructure-tagging study of
Ref.~\cite{Park:2017rfb}), and connects naturally to
the low-$r_{\mathrm{inv}}$ substructure strategy identified at the
FCC-ee~\cite{Cazzaniga:2026fcc}. SHAP has been used before to rank the
inputs of a deep-network tagger for photon-enriched semi-visible jets
at a single benchmark point, where $p_TD$ is likewise the leading
substructure input~\cite{Cazzaniga:2024pej}, and Shapley-value
interpretation of boosted-decision-tree and deep-network classifiers
in collider physics is
established~\cite{Grojean:2020ech,Khot:2022aky,Bhattacherjee:2022gjq,Vent:2025ufb};
the point-by-point map across the $(m_{Z'}, r_{\mathrm{inv}})$ plane
is, to our knowledge, new. 
The ranking is tested in four ways. The leading observable is the
same in all four independent trainings at all but one of the 30
points, and at most points it is the same
whether the attribution is averaged over the signal events or over the
background events alone; at the few points where the two leading shares differ by less than 0.03
the identity of the leader carries no information. A permutation
test -- the drop of the out-of-fold AUC when one observable is replaced
by values drawn from the same equal-weight mixture of the two classes
-- gives the same leading observable at most points and
rankings correlated with the SHAP rankings; where it differs, it is mostly the multiplicity of the other jet that
leads. The two leading substructure
observables are strongly anticorrelated, in the signal windows and in the background alike,
and the standard evaluation of Shapley values assumes independent
inputs, so that attributions can be distorted for correlated ones -- in
quark/gluon tagging the ranking of $p_TD$ and of the multiplicity
changes between the original and a decorrelated input
set~\cite{Vent:2025ufb}, and different interpretability metrics can
rank correlated substructure inputs
inconsistently~\cite{Khot:2022aky}. The windowed classifiers are
therefore retrained at 7 grid points with groups of observables
removed (Table~\ref{tab:ablation}). Removing the two $p_TD$ values or the two
multiplicities alone lowers the AUC much less than removing both
pairs, which costs 0.052--0.077,
2.9--5.3 times the sum of the two
single removals: each of the two observables largely replaces the
other, and the split of the attribution between them -- including
which of the two leads at a given point -- is not a stable property of
the classifiers, while their joint share
(36--67\% for
$r_{\mathrm{inv}}\leq0.5$) is; both are statements about these models, trained on these
observables and samples, and not measurements of a physical information content, causal
statements or generator-independent results. Without any substructure observable the
AUC falls to 0.78--0.83 and the rejection at
$\varepsilon_S=0.7$ to 3.7--5.0, and
without $R_T$, $\min\Delta\phi$ and the jet masses it falls by
0.003--0.019 only: at $r_{\mathrm{inv}}=0.3$--$0.5$ the
separation in the window rests on the jet substructure. At
$r_{\mathrm{inv}}=0.7$ and 0.9 (lower block of Table~\ref{tab:ablation}) neither class of
observables suffices: with the event-level observables and jet masses only, or with the substructure observables
only, the rejection factor falls by at least 38\%. The
attributions are path-dependent TreeSHAP values, and the statements of
this section are made at the level of observable classes -- dispersion
and multiplicity versus kinematic shape -- rather than of a single
ranked observable.

\begin{table}
\caption{Windowed AUC of the full classifier and its change when
groups of observables are removed and the classifier is retrained with
the same protocol: without the two $p_TD$ values, without the two
constituent multiplicities, without both pairs, with the event-level
observables and jet masses only ($R_T$, $\min\Delta\phi$, $m(j_{1,2})$),
and with the twelve substructure observables only. The training spread
of the differences is at most 0.005 in the upper block and
0.008 in the lower block ($r_{\mathrm{inv}}=0.7$ and 0.9).}
\label{tab:ablation}
\centering
\footnotesize
\setlength{\tabcolsep}{2pt}
\begin{tabular}{rrcccccc}
\hline\noalign{\smallskip}
$m_{Z'}$ & $r_{\mathrm{inv}}$ & AUC & no $p_TD$ & no $n_{\rm const}$ & neither & event & substr. \\
\noalign{\smallskip}\hline\noalign{\smallskip}
2 & 0.3 & 0.939 & $-0.015$ & $-0.004$ & $-0.058$ & $-0.120$ & $-0.019$ \\
5 & 0.3 & 0.972 & $-0.009$ & $-0.007$ & $-0.072$ & $-0.146$ & $-0.011$ \\
10 & 0.3 & 0.981 & $-0.007$ & $-0.009$ & $-0.074$ & $-0.159$ & $-0.008$ \\
15 & 0.3 & 0.986 & $-0.003$ & $-0.011$ & $-0.059$ & $-0.155$ & $-0.004$ \\
20 & 0.3 & 0.987 & $-0.002$ & $-0.011$ & $-0.069$ & $-0.176$ & $-0.003$ \\
30 & 0.3 & 0.989 & $-0.001$ & $-0.016$ & $-0.052$ & $-0.177$ & $-0.003$ \\
30 & 0.5 & 0.966 & $-0.006$ & $-0.021$ & $-0.077$ & $-0.187$ & $-0.008$ \\
\noalign{\smallskip}\hline\noalign{\smallskip}
2 & 0.7 & 0.907 & $-0.012$ & $-0.003$ & $-0.027$ & $-0.070$ & $-0.096$ \\
2 & 0.9 & 0.902 & $-0.008$ & $-0.001$ & $-0.015$ & $-0.035$ & $-0.193$ \\
10 & 0.7 & 0.923 & $-0.024$ & $-0.001$ & $-0.056$ & $-0.111$ & $-0.044$ \\
10 & 0.9 & 0.906 & $-0.011$ & $-0.007$ & $-0.021$ & $-0.042$ & $-0.084$ \\
30 & 0.7 & 0.913 & $-0.017$ & $-0.008$ & $-0.057$ & $-0.115$ & $-0.037$ \\
30 & 0.9 & 0.826 & $-0.006$ & $-0.010$ & $-0.012$ & $-0.052$ & $-0.065$ \\
\noalign{\smallskip}\hline
\end{tabular}
\end{table}

\section{Robustness}
\label{sec:robustness}
\begin{table*}
\caption{Sideband-extrapolation closure test: shift of the window background when it is extrapolated from the sidebands with
the window bins excluded, in per cent of the window background $B$ and in events (not the result of a signal-plus-background
fit), and the smallest ($r_{\mathrm{inv}}=0.9$) and the largest ($r_{\mathrm{inv}}=0.3$) benchmark signal yield in the window,
in events.}
\label{tab:closure}
\centering
\small
\begin{tabular}{lccccc}
\hline\noalign{\smallskip}
$m_{Z'}$ [TeV] & 5 & 10 & 15 & 20 & 30 \\
\noalign{\smallskip}\hline\noalign{\smallskip}
Shift of the window background [\% of $B$] & $+4.0$ & $+11.7$ & $+7.8$ & $+1.5$ & $-11.4$ \\
Shift of the window background [events] & $2.7\times10^{6}$ & $4.1\times10^{5}$ & 36974 & 1767 & 1144 \\
Smallest benchmark signal yield [events] & $2.60\times10^{5}$ & 12297 & 1252 & 202 & 6.84 \\
Largest benchmark signal yield [events] & $3.95\times10^{6}$ & $2.41\times10^{5}$ & 31582 & 5622 & 221 \\
\noalign{\smallskip}\hline
\end{tabular}
\end{table*}

\begin{figure*}
\centering
\includegraphics[width=0.98\textwidth]{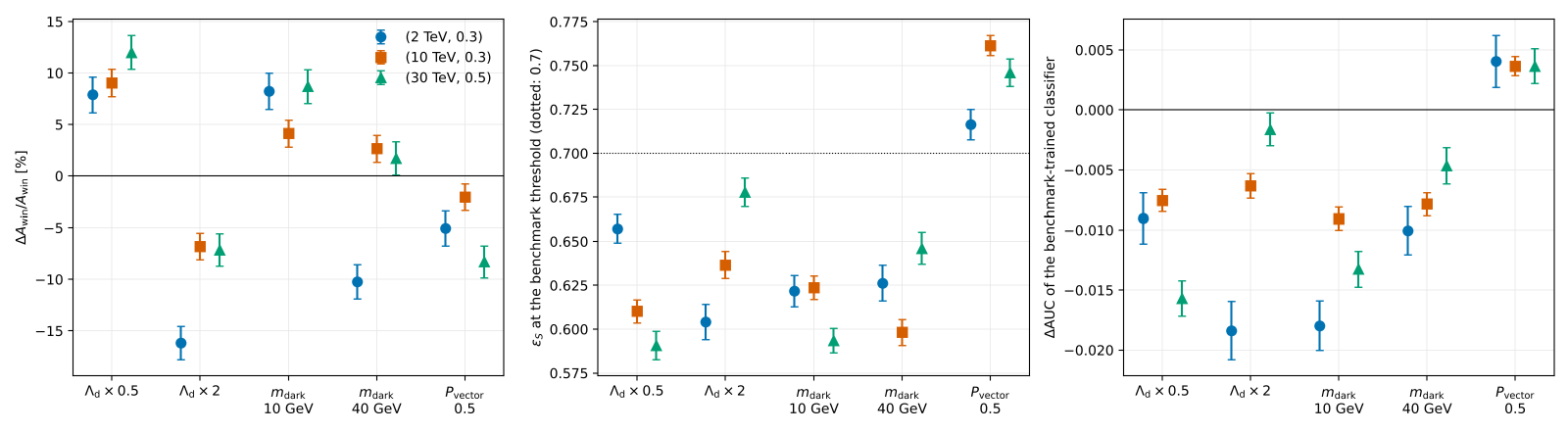}
\caption{Signal-model robustness at the three reference points. Left:
relative change of the in-window signal yield $A_{\rm win}$ with
respect to the benchmark for each dark-sector variation (error bars:
statistical uncertainty of the variation and benchmark samples).
Centre: signal efficiency of the benchmark-trained windowed classifier
at the threshold that gives $\varepsilon_S=0.7$ on the benchmark
sample. Right: change of the AUC of the same classifier (centre and
right: bootstrap uncertainties of the signal samples).}
\label{fig:robustness}
\end{figure*}

Two classes of robustness checks are performed. First, the
background-fit systematic is assessed by varying the fit lower
boundary (1.5--4~TeV) and the model order (1--3): the window
backgrounds change by at most 1.1\%, leaving every exclusion conclusion unchanged. A sideband-extrapolation closure
test refits the background with the window bins excluded, from a
local sideband ($0.5<m_T/m_{Z'}<2$) with a first-order model, and
extrapolates into the window; Table~\ref{tab:closure} gives the shifts of the window backgrounds from 5 to 30~TeV (at
2~TeV only the upper sideband lies above the 1.5~TeV fit threshold
and the one-sided test is not meaningful). These shifts are set by the
effective statistics of the simulated sidebands and bound the
background-shape uncertainty that a simulation-based background
estimate carries. The corresponding differences in events (not the result of a signal-plus-background fit)
exceed the largest benchmark signal yield in the window
at 10, 15 and 30~TeV and lie within the range of the benchmark
yields at 5 and 20~TeV. The statistics-limited significances from 10~TeV upwards
therefore presume a background shape known at the per-cent level,
which a data-driven analysis would have to establish from the
$10^4$--$10^9$ sideband events available there; the simulated
sidebands do not establish it.
Second, the dark-sector modelling dependence is probed by
regenerating three reference points -- $(2~\mathrm{TeV},0.3)$,
$(10~\mathrm{TeV},0.3)$ and $(30~\mathrm{TeV},0.5)$ -- with the
simulation chain of Sec.~\ref{sec:simulation} under five variations
of the hidden-sector parameters, 50\,000 events
each: $m_{\mathrm{dark}}=10$ and 40~GeV (with $\Lambda_{\mathrm{d}}$
following the benchmark relation, 20.2 and 61.2~GeV instead of
35.2~GeV), $\Lambda_{\mathrm{d}}$ scaled by 0.5 and 2 at fixed
$m_{\mathrm{dark}}$ as a coupling-strength proxy, and the
vector-meson fraction lowered from 0.75 to 0.5, a representative lower value (in the
mass-dependent prescription of Ref.~\cite{Liu:2025bbc} the fraction decreases with the
mass splitting of the $\pi_{\mathrm{d}},\rho_{\mathrm{d}}$ spectrum); the
same benchmark and similar variations are used in the LHC regression
study of Ref.~\cite{Li:2026rfq}, and a contrastive-learning study
quantifies the dependence of a semi-visible-jet tagger on such
variations at the LHC~\cite{Favaro:2025pgz}. The variations act
on the shower as intended: the mean number of dark hadrons per event
rises for $m_{\mathrm{dark}}=10$~GeV and falls for
40~GeV (Table~\ref{tab:darkvar}). Each variation is compared with its benchmark through the
in-window signal yield $A_{\rm win}=A_{\rm sel}f_{\rm win}$ and
through the response of the benchmark-trained windowed classifier,
which is applied to the variation samples without retraining and with
the threshold of the $\varepsilon_S=0.7$ working point fixed on the
benchmark sample (Fig.~\ref{fig:robustness}, Table~\ref{tab:darkvar}). Above 2~TeV the change of the yield is carried almost
entirely by the window fraction, i.e. by a
shift of the transverse-mass distribution relative to the window.
The largest excursion, $-16\%$ for
$\Lambda_{\mathrm{d}}\times2$ at (2~TeV, 0.3), would change the
recast coupling limits by $9\%$
($g_q^{95}\propto A_{\rm win}^{-1/2}$ in the regime
$\sigma\mathcal{B}\propto g_q^2$ of Sec.~\ref{sec:sensitivity}) and
could change the
classification of only those points that lie within that margin of a
threshold: none for the $5\sigma$ reach and
(15~TeV, 0.9), (30~TeV, 0.3) for the 95\% CL exclusion. The
benchmark-trained classifier responds to the dark-sector parameters:
at the benchmark threshold its signal efficiency is
0.59--0.76 instead of 0.70, and together with the change of $A_{\rm win}$ the
signal yield after the classifier cut is
0.72--1.07 times the benchmark yield
(Table~\ref{tab:darkvar}). With the
background of the benchmark selection, the post-cut $Z_{3\%}$ of
Table~\ref{tab:bdt} stays above 5 for all 15 variation samples.
A classifier trained on one dark-sector benchmark thus loses up to
0.11 of its 0.70 signal efficiency on another, a model dependence
of the classifier selection that is of the same size as that of the
window yield. The SHAP attributions are not re-derived on the
variation samples, so no statement is made on the stability of the map
of Sec.~\ref{sec:interpretation} under these variations.

\begin{table*}
\caption{Dark-sector variations at the three reference points: mean number of dark hadrons per event for the benchmark and
for the two variations of $m_{\mathrm{dark}}$; change of the in-window signal yield $A_{\rm win}$, as the range over the five
variations and for $m_{\mathrm{dark}}=40$~GeV; signal yield after the classifier cut relative to the benchmark yield (range
over the variations); and post-cut $Z_{3\%}$ for the benchmark and its range over the variations (benchmark-trained
classifier at its benchmark threshold, background of the benchmark selection).}
\label{tab:darkvar}
\centering
\small
\begin{tabular}{lccc}
\hline\noalign{\smallskip}
 & (2~TeV, 0.3) & (10~TeV, 0.3) & (30~TeV, 0.5) \\
\noalign{\smallskip}\hline\noalign{\smallskip}
Dark hadrons per event: benchmark & 16 & 33 & 52 \\
\quad $m_{\mathrm{dark}}=10$~GeV & 23 & 45 & 69 \\
\quad $m_{\mathrm{dark}}=40$~GeV & 11 & 25 & 39 \\
Change of $A_{\rm win}$ [\%]: range over the variations & $-16$ to $+8$ & $-7$ to $+9$ & $-8$ to $+12$ \\
\quad $m_{\mathrm{dark}}=40$~GeV & $-10$ & $+3$ & $+2$ \\
Yield after the classifier cut / benchmark yield & 0.72--1.01 & 0.85--1.07 & 0.90--0.98 \\
$Z_{3\%}$ after the cut: benchmark & 11.1 & 171 & 6.8 \\
\quad range over the variations & 8.3--11.2 & 155--177 & 6.2--6.7 \\
\noalign{\smallskip}\hline
\end{tabular}
\end{table*}

When the effects quantified separately in this work -- the samples without events in a window,
the multi-boson weights, the bias of the fit method, the finite width and the low-$\hat p_T$
$t\bar t$ component -- are applied together, the 22 counting and 19 fixed-degree fit points
at $5\sigma$ and the 22 exclusions of the fit are the same in every combination;
with the degree chosen on the data 17--19 points remain at $5\sigma$,
(20~TeV, 0.1) and (20~TeV, 0.3) being the two that can fall below, and the counting exclusion of
(30~TeV, 0.3) is lost in part of the combinations. This is a sensitivity reading and not a
statistical combination of uncertainties.

Generator dependence is not probed: the dark shower and its
hadronization are those of \textsc{Pythia}~8.312 at every point, and
the leading observables of Sec.~\ref{sec:interpretation} -- the
constituent multiplicity and $p_TD$ -- are among those most sensitive
to the shower and hadronization model. For Standard-Model
quark/gluon tagging, constituent-based taggers have been compared on \textsc{Pythia} and
\textsc{Herwig}~7 samples~\cite{Vent:2025ufb}, and a
Kolmogorov--Arnold-network analysis locates the
\textsc{Pythia}--\textsc{Herwig} difference of dijet events in the
multiplicity at shower level and in the jet mass and shape after
hadronization~\cite{Chattopadhyay:2026kan}. An angular-ordered dark
shower with cluster hadronization exists in
\textsc{Herwig}~7~\cite{Kulkarni:2024okx}; a comparison of
semi-visible-jet substructure between the two generators at this
benchmark is not available in the literature, and the generator
systematic of the attribution map is not quantified here.

\section{Conclusions and outlook}
\label{sec:conclusions}
We have presented, to our knowledge, the first detector-simulated
sensitivity projection for $s$-channel $Z'$-portal semi-visible jets at the
FCC-hh, with a background model that includes, besides QCD multijet
and electroweak production, the $W/Z$ emission inside QCD dijet events
that mimics the signal topology and supplies 26--27\% of the
window background from 10 to 30~TeV.

With 30~ab$^{-1}$ and no pileup, the
single-window counting analysis excludes at 95\% CL 24 of the 30 benchmark
points, among them every point at 2, 5 and 10~TeV and, marginally,
$r_{\mathrm{inv}}=0.3$ at 30~TeV, and reaches
an expected local significance of $5\sigma$, for an exactly known background, at 22 points, up to 20~TeV
for $r_{\mathrm{inv}}\leq0.5$ (Table~\ref{tab:reachsum}); no 30~TeV
point reaches $5\sigma$, and from 10~TeV upwards the statistics-limited numbers
presume a background shape known at the per-cent level, which the
simulated sidebands do not establish and the data sidebands would have
to provide.

A joint fit of each window and its sidebands with a profiled
background function, which replaces the assumption of a known background by that of a smooth
functional family, retains
$5\sigma$ at 19 points, up to 20~TeV for
$r_{\mathrm{inv}}\leq0.3$, and excludes 22 points, up
to 20~TeV for $r_{\mathrm{inv}}\leq0.5$; no 30~TeV point is excluded by the
fit. These numbers hold if the family describes the true background, which the simulation
cannot establish at the precision that a $5\sigma$ claim
requires; with the degree of the function chosen on the data and the quantified
corrections applied together 17--19 points remain at $5\sigma$.

The loss
of sensitivity at high $r_{\mathrm{inv}}$ and high mass is a property
of the transverse-mass signature, whose peak moves below the resonance
mass as the shower becomes invisible; an $r_{\mathrm{inv}}$-dependent
window recovers up to a factor 1.72 in
significance there. Under
an unconstrained 3\% background-normalization systematic the
counting-experiment significance drops to $Z\leq2.15$, so that
the projection at every mass rests on constraining the background
normalization through the $m_T$ shape or on the classifier selection.

Recast at fixed $g_{\chi}=0.5$ with the four-flavour dark-sector
width, the statistics-limited limits exclude quark couplings down to
$g_q\simeq0.0078$ at 2~TeV and $g_q\simeq0.0749$
at 20~TeV for $r_{\mathrm{inv}}=0.5$, and
$g_q\simeq0.227$ at (30~TeV,
0.3), within the narrow-width validity of the
recast.

The mass-windowed substructure classifier, deployed as a
selection at 70\% signal efficiency, reduces the in-window background
by factors of $22 \pm 4$ to $(3.7 \pm 0.9)\times10^{2}$ at the
reference points and raises $Z_{3\%}$ above 5 at
21 of the 30 grid points,
10 of them with at least 20 effective
simulated background events surviving and 4 when the statistical
uncertainty of that background is included; for
$r_{\mathrm{inv}}\leq0.3$ and $m_{Z'}\geq10$~TeV it leaves a signal-dominated
selection ($S/B\geq10$) whose significance is far less sensitive to the precision of
the simulated background (though not to unmodelled backgrounds in the tail), while at 2~TeV and at (30~TeV, 0.5) the gain is
real only if the post-cut background is determined to about
7\% and 8\%,
respectively, from data, beyond what the simulated statistics
establish here. The rejection rests largely on the jet $p_TD$ and the constituent
multiplicities, the working point does not transfer to a different definition of the
soft jet constituents, and the performance under FCC-hh pileup is not demonstrated.

The
SHAP attributions of the thirty windowed classifiers, evaluated out of
fold on a class-balanced sample of fixed composition, locate the
discriminating information: the subleading-jet $p_TD$ leads at low
mass and intermediate $r_{\mathrm{inv}}$, the constituent multiplicity
takes over at low $r_{\mathrm{inv}}$ and high mass -- the two are
largely interchangeable, and removing both lowers the AUC by
0.052--0.077 -- and $R_T$ leads at
$r_{\mathrm{inv}}=0.9$. Under variations of $m_{\mathrm{dark}}$,
$\Lambda_{\mathrm{d}}$ and the vector-meson fraction the in-window
signal yield changes by up to $-16\%$ and the signal
efficiency of the benchmark-trained classifier at its 70\% working
point moves to 0.59--0.76, so that the yield after the
classifier cut is 0.72--1.07 times the
benchmark value.

Three components of the background are quantified at generator level and are not part of the
detector-level background model: $t\bar t$ production below the lower $\hat p_T$ edge of the
samples, which reaches the windows through hard initial-state radiation; the
low-$\hat p_T$ part of the lowest $t\bar t$ slice, which the weighted sample populates sparsely;
and the $W/Z$ radiation below the lowest simulated slice. Neither these nor the extrapolated tails of the samples without events in the
highest windows change the counting or the fixed-degree fit classification of any grid point;
they weaken further the results that Sec.~\ref{sec:robustness} identifies as fragile. Their share of the background
after the classifier selection is not determined.

Relative to the LHC semi-visible-jet analyses that combine event
kinematics with substructure
networks~\cite{CMS:2026svjlep,ATLAS:2025svj,Avendano-Bernal:2026gax},
this work operates at 100~TeV and mediator masses up to 30~TeV,
derives a per-point attribution map rather than a single tagger,
probes the dark-sector parameter dependence of both the yields and
the discrimination, and includes the $W/Z$-radiation background with
a full $\hat p_T$ partition of the electroweak samples. Relative to
the FCC-ee Higgs-portal study~\cite{Cazzaniga:2026fcc} it addresses
the $s$-channel $Z'$ portal at a hadron collider in the multi-TeV
regime; relative to the Hidden Valley study of multi-boson final
states at 100~TeV~\cite{Cacciapaglia:2025mbs} it includes the
invisible fraction, a detector simulation and a classifier; and
relative to the regression of the invisible fraction at the same
benchmark~\cite{Li:2026rfq} it is a classification and sensitivity
study whose dark-sector variations are quantified for the signal
yields and for the response of the benchmark-trained classifier.
Natural extensions include $t$-channel production, $N$-subjettiness
and timing observables, the recovery of the high-$r_{\mathrm{inv}}$
region with mass variables designed for semi-visible
final states~\cite{Pedro:2023sdp,Liu:2024svjx}, and data-driven background
strategies for the highest masses.

\end{document}